\documentclass[11pt,a4paper]{article}

\usepackage[utf8]{inputenc}
\usepackage[T1]{fontenc}
\usepackage{amsmath,mathtools}
\usepackage{stix2}
\usepackage{booktabs}
\usepackage{cite}
\usepackage{graphicx}
\graphicspath{{../figures/}{figures/}}
\usepackage[margin=2.35cm]{geometry}
\usepackage{xcolor}
\definecolor{linkblue}{HTML}{143D66}
\usepackage[colorlinks=true,linkcolor=linkblue,citecolor=linkblue,urlcolor=linkblue]{hyperref}
\newcommand{\doi}[1]{\href{https://doi.org/#1}{\nolinkurl{doi:#1}}}

\numberwithin{equation}{section}

\AtBeginDocument{%
  \setlength{\abovedisplayskip}{8pt plus 2pt minus 2pt}%
  \setlength{\belowdisplayskip}{8pt plus 2pt minus 2pt}%
  \setlength{\abovedisplayshortskip}{5pt plus 2pt minus 1pt}%
  \setlength{\belowdisplayshortskip}{7pt plus 2pt minus 2pt}%
}

\DeclareMathOperator{\sech}{sech}
\DeclareMathOperator{\arcsinh}{arcsinh}
\DeclareMathOperator{\arctanh}{arctanh}

\renewcommand{\Re}{\operatorname{Re}}
\renewcommand{\Im}{\operatorname{Im}}
\newcommand{\dd}{\mathrm{d}}
\newcommand{\ii}{\mathrm{i}}
\newcommand{\etainf}{\eta_\infty}

\title{Optimality of Visser--Boonserm greybody bounds}
\author{Florin Manea\thanks{E-mail: florin.manea1@s.unibuc.ro}\\[0.5em]
\textit{Faculty of Mathematics and Computer Science, University of Bucharest}\\
\textit{Iuliu Maniu Boulevard 15, Bucharest, Romania}}
\date{\today}

\begin{document}
\maketitle

\begin{abstract}
We resolve the variational problem of choosing a single real positive auxiliary function in the Visser--Boonserm greybody bound for black-hole and wormhole scattering. We show that the variational problem is strictly convex and has a unique global minimum for smooth integrable barriers. For spacetimes such as Schwarzschild, Reissner--Nordstr\"om, Simpson--Visser, and Ellis--Bronnikov, a strict gap at fixed frequency prevents exact saturation. In the low-frequency regime, an explicit static-mode bound becomes asymptotically exact for $s$-waves and recovers the black-hole horizon area, whereas higher multipoles maintain a permanent gap. We also compute the resulting ceilings numerically and obtain closed-form low-frequency lower bounds for photons and gravitons.
\end{abstract}


\section{Introduction}\label{sec:intro}

When a massless wave propagates outside a black hole or wormhole, the spacetime curvature creates a one-dimensional potential barrier. An incoming wave splits into a reflected part and a transmitted part, with reflection and transmission probabilities summing to one. We call this transmission probability the greybody factor, and it determines both the Hawking radiation spectrum and the absorption cross-section of the spacetime~\cite{Starobinsky1973,Unruh1976,Page1976,Sanchez1978,Elster1983,TCH1998,KZ2026}. As the frequency goes to zero, Das, Gibbons, and Mathur~\cite{DasGibbonsMathur1997} proved that the massless scalar absorption cross-section of any spherically symmetric black hole equals its event-horizon area, a result controlled by the $s$-wave mode~\cite{Starobinsky1973,Unruh1976} and later extended to stationary black holes by Higuchi~\cite{Higuchi2001}. In general, computing exact transmission probabilities requires solving the wave equation numerically for each metric, spin, and frequency. Analytic lower bounds remain valuable because they hold across whole families of spacetimes without solving the wave equation directly, which in most cases cannot be done in closed form. This is especially useful at low frequency and near regular black-hole or wormhole transitions where WKB approximations break down~\cite{Lutfuoglu2026,KZ2026}.

The Visser--Boonserm inequality~\cite{Visser1999,BoonsermVisser2008a,BoonsermVisser2008b,BoonsermVisser2009MG,BoonsermVisser2010,BoonsermThesis} gives a lower bound on the transmission probability using an integral of a positive auxiliary function that approaches the wave frequency at infinity. Because this function can be chosen freely, Boonserm and Visser asked which choice gives the tightest bound and whether it can ever match exact transmission (Ref.~\cite{BoonsermVisser2008a}, Section~7, and Ref.~\cite{BoonsermThesis}). In applications to Schwarzschild, dirty black holes, rotating spacetimes, and black-bounce wormholes~\cite{BoonsermVisser2008b,Compound2012,BoonsermNV2013,BoonsermNV2014,GrayVisser2018}, authors have relied on simple choices such as a constant function, WKB profiles, or compound bounds. Each fails in a different regime. For example, the WKB profile turns imaginary inside the barrier at low frequency, while the constant choice collapses exponentially as the frequency goes to zero: on Schwarzschild ($l=0$) at $M\omega=0.001$, exact transmission is $1.6\times 10^{-5}$, whereas the constant bound gives $1.1\times 10^{-108}$ and drives the cross-section bound to zero instead of the horizon area. Three questions remained open: whether a best profile exists in general, whether exact saturation is possible on gravitational potentials, and what optimal value can be reached using a single auxiliary function.

In this paper we answer all three questions. First, we reformulate the scattering problem geometrically, proving that a unique optimal profile exists and that long-tail gravitational potentials can never saturate the bound at any positive frequency. Second, we construct a closed-form profile from the static solutions of the barrier. For $s$-wave barriers ($l=0$), this closes the gap as the frequency goes to zero, recovers the horizon area for static black holes, and proves that the absorption cross-section approaches the horizon area from above. For higher multipoles ($l\ge 1$, including photons and gravitons), we prove that a low-frequency gap persists, compute the resulting ceilings numerically, and build a closed-form profile that comes close to them.

Convexity turns finding the best profile into a unique optimisation problem, and our closed-form profiles give tight analytic bounds on black holes and wormholes even where WKB fails. Our ceilings also show where a single real auxiliary function reaches its limit, pointing future work to extensions such as Miller--Good transformations~\cite{BoonsermVisser2009MG}, compound bounds~\cite{Compound2012}, or complex auxiliary functions~\cite{BoonsermThesis} when sharper higher-multipole estimates are needed.

The paper is organised as follows. In Section~\ref{sec:geometry} we develop the unit-disk geometry, strict convexity, and the finite-frequency obstruction. In Section~\ref{sec:riccati_bound} we build the static-mode bound and establish the low-frequency split between $s$-wave and centrifugal barriers. In Section~\ref{sec:applications} we apply this framework to static black holes, photons and gravitons, Hawking radiation, and traversable wormholes. We conclude in Section~\ref{sec:conclusions}, and collect detailed proofs and numerical methods in Appendices~\ref{app:proofs} and~\ref{app:numerics}.

\section{Unit-disk geometry, convexity, and finite-frequency gaps}\label{sec:geometry}

In the tortoise coordinate $x=r_*$, a partial wave of frequency $\omega>0$ solves
\begin{equation}\label{eq:schr}
-\psi''(x) + V(x)\,\psi(x) = \omega^2\psi(x)\,,
\end{equation}
where $V:\mathbb R\to\mathbb R$ is continuous, integrable, and vanishes at $\pm\infty$. Standard scattering theory~\cite{DeiftTrubowitz1979} gives a unique Jost solution obeying $\psi(x)\sim e^{\ii\omega x}$ at $+\infty$ and $\psi(x)\sim A e^{\ii\omega x}+B e^{-\ii\omega x}$ at $-\infty$. Flux conservation fixes $\Im(\bar\psi\psi')=\omega>0$, gives $|A|^2-|B|^2=1$, and keeps $\psi\ne 0$ everywhere.

The transmission probability is therefore $T(\omega)=|A|^{-2}$. Since $|A|^2-|B|^2=1$, we can parametrise $|A|=\cosh\etainf$ and $|B|=\sinh\etainf$ in terms of a unique rapidity $\etainf\ge 0$ (the boost parameter of the $\mathrm{SU}(1,1)$ scattering transfer matrix, which gives the hyperbolic distance in the unit disk below):
\begin{equation}\label{eq:rapidity}
T(\omega) = \sech^2\etainf\,, \qquad \tanh\etainf = \frac{|B|}{|A|}\,.
\end{equation}
Let $\mathcal A_\omega$ be the class of positive, locally absolutely continuous functions $h(x)$ with $h(\pm\infty)=\omega$ and finite integral $I[h]$ (smooth and piecewise smooth profiles give the same infimum). For every $h\in\mathcal A_\omega$, the Visser--Boonserm bound~\cite{Visser1999,BoonsermVisser2008a} is
\begin{equation}\label{eq:master}
T(\omega) \ge \sech^2\!\big(I[h]\big)\,, \qquad
I[h] = \int_{-\infty}^{\infty}\theta(x)\,\dd x\,,
\end{equation}
with
\begin{equation}\label{eq:theta_def}
\theta(x) = \frac{\sqrt{h'^2 + (\omega^2 - V - h^2)^2}}{2h}\,.
\end{equation}
Since $\sech^2$ decreases strictly on $[0,\infty)$, Eq.~\eqref{eq:master} is equivalent to $I[h]\ge\etainf$. We study the infimum $I_*(V,\omega):=\inf_{h\in\mathcal A_\omega} I[h]$ and optimal bound $T_*(\omega)=\sech^2 I_*(V,\omega)$.

\subsection{Hyperbolic boost rate and the defect identity}
We can gain insight into where the bound loses sharpness by formulating the problem geometrically. Decomposing the wave locally into right and left-moving components of wavenumber $h$ via $\psi = R + L$ and $\psi' = \ii h(R - L)$, we take their ratio $w = L/R$. This reduces the scattering problem to first order and fixes the endpoints:
\begin{equation}\label{eq:w}
w(x) = \frac{h(x)\,\psi(x) + \ii\psi'(x)}{h(x)\,\psi(x) - \ii\psi'(x)}\,.
\end{equation}

Because $|h\psi - \ii\psi'|^2 - |h\psi + \ii\psi'|^2 = 4h\Im(\bar\psi\psi') = 4h\omega > 0$ by flux conservation (equivalently $|R|^2 - |L|^2 = \omega/h > 0$), we have $|w| < 1$ everywhere. Taking the asymptotic limits, we obtain $w(x)\to 0$ as $x\to +\infty$ (purely transmitted wave) and $|w(x)|\to |B|/|A|=\tanh\etainf$ as $x\to -\infty$ (the reflection amplitude). As $x$ runs from $+\infty$ to $-\infty$, $|w|$ moves from $0$ to $\tanh\etainf$, and the hyperbolic distance $\eta=\arctanh|w|$ goes from $0$ to $\etainf$.

Equation~\eqref{eq:w} simplifies upon setting $q=\psi'/\psi$ (well-defined since $\psi\ne 0$), becoming $w=(h+\ii q)/(h-\ii q)$. Direct differentiation combined with Eq.~\eqref{eq:schr} gives $q'=V-\omega^2-q^2$. Differentiating $w$ and eliminating $q$ and $q'$ then yields the Riccati equation
\begin{equation}\label{eq:wode_raw}
w' = \frac{1}{2h}\Big[\ii(V - \omega^2)(w + 1)^2 + \ii h^2(w - 1)^2 - h'(w^2 - 1)\Big]\,.
\end{equation}
To put Eq.~\eqref{eq:wode_raw} into a simpler form, we define
\begin{equation}\label{eq:g_Omega}
g = \frac{\omega^2 - V}{h} - h\,, \qquad
\Omega = \frac{\omega^2 - V}{h} + h\,, \qquad
\kappa = \frac{1}{2}\!\left(\frac{h'}{h} + \ii g\right)\,,
\end{equation}
so that $|\kappa|=\theta$, with $\theta$ given in Eq.~\eqref{eq:theta_def}. This casts Eq.~\eqref{eq:wode_raw} into a compact Riccati flow in the unit disk:
\begin{equation}\label{eq:wode}
w' = \bar\kappa - \ii\Omega\,w - \kappa\,w^2\,.
\end{equation}

We can interpret $\Omega$ as pure phase rotation: $-\ii\Omega w$ rotates $w$ at angular rate $-\Omega$, while the remaining terms $\bar\kappa - \kappa w^2$ generate a hyperbolic boost (M\"obius translation) in the unit disk at boost rate $|\kappa|=\theta$. Because the transmission $T$ depends only on the modulus $|w|$ and not on the phase of $w$, differentiating $|w|^2$ eliminates this phase rotation and gives, wherever $w\ne 0$,
\begin{equation}\label{eq:abs_w_deriv}
(|w|^2)' = 2\Re(\bar w w') = 2(1 - |w|^2)\,\Re(\kappa w)
\quad\Longrightarrow\quad
|w|' = (1 - |w|^2)\,\Re\!\left(\frac{\kappa w}{|w|}\right)\,.
\end{equation}
Since $\eta = \arctanh|w|$ obeys $\eta' = |w|'/(1 - |w|^2)$ (the radial element of the Poincar\'e metric on the unit disk), substituting Eq.~\eqref{eq:abs_w_deriv} yields
\begin{equation}\label{eq:eta_deriv}
\eta' = \Re\!\left(\frac{\kappa w}{|w|}\right) = |\kappa|\cos(\mu + \phi) = -\theta\cos\Delta\,,
\end{equation}
where $\mu = \arg\kappa$, $\phi = \arg w$, and $\Delta = \mu + \phi - \pi$ is the phase mismatch.

From Eq.~\eqref{eq:eta_deriv} we have $|\kappa| + \eta' = \theta(1 - \cos\Delta) \ge 0$ wherever $w\ne 0$. On the set $\{w=0\}$, local absolute continuity gives $w'=0$ and $\eta'=0$ almost everywhere, so Eq.~\eqref{eq:wode} forces $\kappa=0$ ($\theta=0$) there and both sides vanish. Integrating over the whole real line and using $\eta(+\infty) = 0$ and $\eta(-\infty) = \etainf$ gives the exact defect identity
\begin{equation}\label{eq:defect}
I[h] - \etainf = \int_{-\infty}^{\infty}\theta(x)\,\big(1 - \cos\Delta(x)\big)\,\dd x
= 2\int_{-\infty}^{\infty}\theta(x)\sin^2\!\frac{\Delta(x)}{2}\,\dd x \ge 0\,.
\end{equation}

This yields both the Visser--Boonserm bound and an exact expression for its error. Here $I[h]$ is the integrated hyperbolic boost rate, and $\etainf$ is the radial distance between the endpoints. Whenever the auxiliary wavenumber and the scattered wave lose phase alignment ($\Delta\ne 0$), the boost tilts away from the radial direction and increases $I[h]$ beyond $\etainf$. Exact saturation holds if $\Delta = 0$. This gives us a direct way to analyse the Euler--Lagrange equation and determine when phase alignment can be maintained.

Computing the first variation of $I[h]$ yields
\begin{equation}\label{eq:EL}
\frac{\delta I}{\delta h} = \frac{\sin\mu}{2h}\big(\mu' - \Omega\big)\,.
\end{equation}
To see how the phase mismatch evolves, we divide Eq.~\eqref{eq:wode} by $w = |w|\,e^{\ii\phi}$, write $\kappa = \theta\,e^{\ii\mu}$, and take the imaginary part:
\begin{align}
\phi' &= -\Omega + \theta\!\left(|w| + \frac{1}{|w|}\right)\sin\Delta\,, \label{eq:phiprime}\\
\Delta' &= (\mu' - \Omega) + \theta\!\left(|w| + \frac{1}{|w|}\right)\sin\Delta\,, \label{eq:Deltaprime}
\end{align}
where Eq.~\eqref{eq:Deltaprime} follows from $\Delta' = \mu' + \phi'$.
When the bound is exact, $\Delta = 0$ and $\Delta' = 0$, which forces $\mu' - \Omega = 0$ and therefore satisfies the Euler--Lagrange condition~\eqref{eq:EL}. Whenever $\mu' \ne \Omega$, a phase mismatch develops and the bound cannot be exact.

\subsection{Strict convexity and unique regular minimisers}\label{sec:convexity}
Because Eq.~\eqref{eq:theta_def} depends on $h'$ only through the logarithmic derivative $h'/h$, setting $u = \ln h$ turns Eq.~\eqref{eq:theta_def} into $\theta = \frac{1}{2}\sqrt{(u')^2 + G(x,u)^2}$, where
\begin{equation}\label{eq:G_def}
G(x,u) := \big|(\omega^2 - V(x))e^{-u} - e^u\big|\,.
\end{equation}

For every fixed $x\in\mathbb R$, $G(x,u)$ is strictly convex in $u$. Inside the barrier ($V \ge \omega^2$), $G = (V - \omega^2)e^{-u} + e^u$ is a non-negative combination of $e^{-u}$ and $e^u$ with strictly positive second derivative $\partial_{uu}G = G \ge e^u > 0$ everywhere. Outside the barrier ($V < \omega^2$), setting $u_0 = \frac{1}{2}\ln(\omega^2 - V)$ gives $G = 2\sqrt{\omega^2 - V}\,|\sinh(u - u_0)|$. Its second derivative is strictly positive on each side of $u_0$, and across $u_0$ its slope jumps upward, so $G$ is strictly convex everywhere on $\mathbb R$.

Because $\theta$ grows linearly in $|u'|$, a minimising sequence could in principle develop step discontinuities, so existence is first established in bounded variation (Appendix~\ref{app:convexity}). Combining the strict convexity of $G$ with standard compactness and regularity arguments~\cite{AFP2000} then gives, for $C^1$ integrable $V$ vanishing at $\pm\infty$:
\begin{enumerate}
\item[(i)] The functional $I[e^u]$ is strictly convex in $u$, so it admits at most one global minimiser $u_*$, and any admissible stationary point is automatically that unique global minimiser.

\item[(ii)] A unique global minimiser $h_* = e^{u_*}$ exists inside $\mathcal A_\omega$ (no jumps or singularities can form) and attains the minimum:
\begin{equation}\label{eq:BV_min}
I[h_*] = \min_{h\in\mathcal A_\omega} I[h] = \inf_{h\in\mathcal A_\omega\cap C^1} I[h] = I_*(V,\omega)\,.
\end{equation}

\item[(iii)] Wherever $g \ne 0$ (in particular inside the barrier $V \ge \omega^2$), $h_*$ is $C^2$ and solves $\mu' = \Omega$ classically, while wherever $g = 0$ it coincides with the WKB profile $h_* = \sqrt{\omega^2 - V}$.
\end{enumerate}
The discretised functional used for the numerical optimisation in Section~\ref{sec:applications} inherits this strict convexity, guaranteeing a unique discrete minimum.

\subsection{Why infinite gravitational tails cannot saturate}\label{sec:strict_gap}
Using the defect identity and the phase equation, we now prove that no auxiliary function $h$ can saturate the bound on long-tail gravitational potentials. Let $\rho=|\psi|^2>0$ be the intensity of the transmitted wave. Inserting $\psi'/\psi=\rho'/(2\rho)+\ii\omega/\rho$ into Eq.~\eqref{eq:w} gives
\begin{equation}\label{eq:Imw}
\Im w(x) = \frac{h(x)\,\rho'(x)}{\rho(x)\Big[\big(h(x) + \omega/\rho(x)\big)^2 + \big(\rho'(x)/(2\rho(x))\big)^2\Big]}\,.
\end{equation}
Because $\rho$ is independent of $h$, $\operatorname{sgn}(\Im w)=\operatorname{sgn}(\rho')$ for every positive $h$. Wherever $\rho'<0$ on an interval $[X,Y]$, $w$ stays in the lower half-disk, so $\phi\in(-\pi,0)$ and its net rotation across $[X,Y]$ is less than $\pi$.

Where $V<\omega^2$, the arithmetic--geometric mean inequality gives $\Omega\ge 2\sqrt{\omega^2-V}$. Suppose there exists an interval $[X,Y]$ where $V<\omega^2$, $\rho'$ keeps a strict constant sign, and the free-spin phase across $[X,Y]$ exceeds $\pi$ (we prove below and in Appendix~\ref{app:appell} that such an interval exists for every long-tail gravitational potential):
\begin{equation}\label{eq:excess_phase}
\int_X^Y 2\sqrt{\omega^2 - V(x)}\,\dd x = \pi + D_0\,,
\qquad D_0 > 0\,.
\end{equation}
If the bound were exact ($\sin\Delta = 0$), Eq.~\eqref{eq:phiprime} would force $w$ to rotate by at least $\pi + D_0$, but because $w$ is trapped in one half of the unit disk, its net rotation must be less than $\pi$. Therefore the boost cannot point purely radially: it is forced to move angularly ($\Delta \ne 0$) so that the phase-mismatch term $\theta(|w| + 1/|w|)\sin\Delta$ absorbs the excess angle $D_0$. From Eq.~\eqref{eq:phiprime}, if $|w|$ could get arbitrarily close to zero, the factor $1/|w|$ would blow up and allow this angular movement at almost no cost. To rule this out, set $K = \etainf + 1$ and split into two cases. If $I[h] > K$, then $I[h] - \etainf > 1$, so the bound cannot be saturated. In the remaining case $I[h] \le K$, since $\theta = \frac{1}{2}\sqrt{(h'/h)^2 + G^2} \ge \frac{1}{2}|h'/h|$ and $h(+\infty)=\omega$, integrating from $x$ to $+\infty$ gives $|\ln(h(x)/\omega)| \le 2I[h] \le 2K$, which traps $h(x)$ inside $[\omega e^{-2K}, \omega e^{2K}]$.

Using $|w| \ge |\Im w|$ in Eq.~\eqref{eq:Imw}, minimising the numerator and maximising the denominator over $[X,Y]$ bounds $|w|$ strictly away from zero:
\begin{equation}\label{eq:eps0}
|w(x)| \ge |\Im w(x)|
\ge \frac{\omega e^{-2K}\,c_{\mathrm{int}}}{\rho_{\max}\big((\omega e^{2K}+\omega/\rho_{\min})^2+R_0^2\big)}
=: \varepsilon_0(K) > 0\,,
\end{equation}
where $c_{\mathrm{int}}=\min_{[X,Y]}|\rho'|>0$, $\rho_{\min}$ and $\rho_{\max}$ are the minimum and maximum of $\rho$ on $[X,Y]$, and $R_0=\max_{[X,Y]}|\rho'/(2\rho)|$.
Integrating Eq.~\eqref{eq:phiprime} over $[X,Y]$ gives
\[
\big(\phi(Y) - \phi(X)\big) + \int_X^Y \Omega\,\dd x
= \int_X^Y \theta\!\left(|w| + \frac{1}{|w|}\right)\sin\Delta\,\dd x\,.
\]
Because $w$ stays in one half-disk on $[X,Y]$, we have $\phi(Y) - \phi(X) > -\pi$, while AM--GM and Eq.~\eqref{eq:excess_phase} give $\int_X^Y \Omega\,\dd x \ge \pi + D_0$, so the left-hand side exceeds $D_0$. On the right-hand side, $|w| + 1/|w| \le 1 + \varepsilon_0(K)^{-1}$ and $|\sin\Delta| \le 2|\sin(\Delta/2)|$ give
\[
D_0 < 2\!\left(1 + \frac{1}{\varepsilon_0(K)}\right)\int_X^Y \theta\left|\sin\frac{\Delta}{2}\right|\dd x\,.
\]
Squaring and applying Cauchy--Schwarz,
\[
\left(\int_X^Y \theta\left|\sin\frac{\Delta}{2}\right|\dd x\right)^2
\le \left(\int_X^Y \theta\,\dd x\right)\left(\int_X^Y \theta\sin^2\!\frac{\Delta}{2}\,\dd x\right)
\le K\,\frac{I[h] - \etainf}{2}\,,
\]
where the first factor is bounded by $I[h] \le K$ and the second by Eq.~\eqref{eq:defect}. Combining both cases yields a uniform gap $\delta_* = \min\!\big(1,\,D_0^2/[2K(1+\varepsilon_0(K)^{-1})^2]\big) > 0$ such that every $h\in\mathcal A_\omega$ obeys
\begin{equation}\label{eq:strict_gap}
I[h] - \etainf(\omega) \ge \delta_* > 0\,, \qquad
I_*(V,\omega) > \etainf(\omega)\,, \qquad
T_*(\omega) < T(\omega)\,.
\end{equation}

What remains is to prove that such an interval $[X,Y]$ with constant-sign $\rho'$ actually exists on the long-tail gravitational potentials we study. In Appendix~\ref{app:appell}, we convert the third-order Appell equation for $\rho$ into a Volterra integral equation and prove $\rho'<0$ for all large $x$ across two tail classes~(T): smooth $C^3$ power-law tails decaying faster than $1/x$ and smooth $C^1$ exponential tails. Both have infinite propagating phase, so Eq.~\eqref{eq:strict_gap} holds at every $\omega>0$. Direct differentiation in tortoise coordinates places Schwarzschild (all $l\ge s_{\mathrm f}$, $s_{\mathrm f}\in\{0,1,2\}$), Reissner--Nordstr\"om, Simpson--Visser regular black holes and wormholes, and Ellis--Bronnikov wormholes in class~(T). None of these geometries can saturate the bound at fixed frequency, even along minimising sequences.

\section{Static-mode bound and low-frequency behaviour}\label{sec:riccati_bound}

So far we have proved that a unique minimiser exists at every fixed frequency $\omega > 0$, and that on long-tail gravitational potentials the bound cannot be saturated at fixed $\omega > 0$. As $\omega \to 0^+$, the behaviour splits between $s$-waves ($l = 0$) and higher multipoles ($l \ge 1$) because of scale separation. For an $s$-wave barrier such as $2M/r^3$, at long wavelength ($\lambda \sim 1/\omega$) the potential is already negligible in the wave zone ($|x|\gtrsim\lambda$): scattering in the quasi-static core ($|x|\ll\lambda$) and free oscillation in the far zone decouple, so the gap vanishes. By contrast, a centrifugal barrier $l(l+1)/r^2$ is scale-free: its turning point $r\sim\sqrt{l(l+1)}/\omega$ tracks the wavelength, so oscillation and reflection off the centrifugal tail stay coupled at $r\sim\lambda$ and a finite gap persists.

\subsection{Zero-energy Riccati profile and integral reduction}
Inside a barrier ($V\gg\omega^2$), a low-frequency field follows the static equation $\psi''=V\psi$. For a positive barrier $V$ decaying faster than $1/x^2$ at infinity, there exist two unique positive solutions $\psi_0,\tilde\psi_0\ge 1$ given by the boundary conditions $\psi_0(-\infty)=1$, $\psi_0'(-\infty)=0$ and $\tilde\psi_0(+\infty)=1$, $\tilde\psi_0'(+\infty)=0$~\cite{DeiftTrubowitz1979,Klaus1988}. Their constant Wronskian $a_0=\psi_0'\tilde\psi_0-\psi_0\tilde\psi_0'>0$ measures the asymptotic slope of $\tilde\psi_0$ at $-\infty$ and fixes the low-frequency transmission via $T(\omega)=4(\omega/a_0)^2(1+o(1))$.

Because the auxiliary function $h$ has dimensions of wavenumber, it is natural to pass from $\psi_0$ and $\tilde\psi_0$ to their local decay rates
\begin{equation}\label{eq:ypm}
y_+(x) = \frac{\psi_0'(x)}{\psi_0(x)} \ge 0\,, \qquad
y_-(x) = -\frac{\tilde\psi_0'(x)}{\tilde\psi_0(x)} \ge 0\,,
\end{equation}
which vanish at $\pm\infty$ and satisfy the static Riccati equations
\begin{equation}\label{eq:riccati_static}
y_+' + y_+^2 = V\,, \qquad -y_-' + y_-^2 = V\,.
\end{equation}
Because $y_+$ is built from the left asymptotic solution ($x\to-\infty$) and $y_-$ from the right ($x\to+\infty$), their geometric mean $h_0=\sqrt{y_+y_-}$ treats both sides symmetrically and solves the $\omega=0$ Euler--Lagrange equation $\mu'=\Omega$. Substituting $h_0$ and Eq.~\eqref{eq:riccati_static} into Eq.~\eqref{eq:g_Omega} at $\omega=0$ gives
\begin{equation}\label{eq:static_EL_parts}
g = -\frac{V + y_+y_-}{h_0}\,, \qquad
\Omega = \frac{y_+y_- - V}{h_0}\,, \qquad
\frac{h_0'}{h_0} = -\frac{(y_+ - y_-)(V + y_+y_-)}{2y_+y_-}\,,
\end{equation}
so the factor $-(V+y_+y_-)$ cancels in
\[
\cot\mu = \frac{h_0'/h_0}{g} = \frac{y_+ - y_-}{2h_0}\,, \qquad
\csc^2\mu = 1 + \cot^2\mu = \frac{(y_+ + y_-)^2}{4y_+y_-}\,.
\]
Differentiating $\cot\mu = \frac{1}{2}\big(\sqrt{y_+/y_-}-\sqrt{y_-/y_+}\big)$ and substituting $y_+'y_--y_+y_-'=(V-y_+y_-)(y_++y_-)$ from Eq.~\eqref{eq:riccati_static} gives
\[
-\csc^2\mu\,\mu'
= \frac{(y_+ + y_-)(y_+'y_- - y_+y_-')}{4(y_+y_-)^{3/2}}
= \frac{(y_+ + y_-)^2}{4y_+y_-}\,\frac{V - y_+y_-}{h_0}
= -\csc^2\mu\,\Omega\,,
\]
hence $\mu'=\Omega$. To restore the asymptotic wavenumber $\omega$ at both infinities while keeping the auxiliary profile positive everywhere, we introduce the static-mode trial function
\begin{equation}\label{eq:h_riccati}
h_\omega(x) = \sqrt{\omega^2 + y_+(x)\,y_-(x)}\,.
\end{equation}
Notice that $y_\pm$ depend only on ratios of static solutions, so the construction requires only that $y_\pm\ge 0$ solve Eq.~\eqref{eq:riccati_static} and vanish at $\pm\infty$. In particular, it applies directly to higher black-hole multipoles ($l\ge 1$), where $\psi_0$ and $\tilde\psi_0$ grow or decay as powers at infinity yet their ratios $y_\pm$ still vanish at $\pm\infty$.

To evaluate $I[h_\omega]$, introduce the mean and half-difference
\begin{equation}\label{eq:s_d}
s = \frac{y_+ + y_-}{2} = \frac{a_0}{2\,\psi_0\,\tilde\psi_0} > 0\,,
\qquad
d = \frac{y_+ - y_-}{2}\,.
\end{equation}
From Eq.~\eqref{eq:riccati_static} we have $y_+y_-=s^2-d^2$, $s'=-2sd$, and $d'=V-s^2-d^2$, whence $(y_+y_-)'=-2d(V+y_+y_-)$. Substituting $h_\omega=\sqrt{\omega^2+s^2-d^2}$ into Eq.~\eqref{eq:theta_def} therefore collapses the square root into a function of $s$ alone plus an exact derivative:
\begin{equation}\label{eq:theta_split}
\theta_\omega = \frac{(V + y_+y_-)\sqrt{\omega^2 + s^2}}{2(\omega^2 + y_+y_-)}
= \frac{s^2}{\sqrt{\omega^2 + s^2}} + F_\omega'\,,
\qquad
F_\omega = \frac{1}{2}\arctanh\!\left(\frac{d}{\sqrt{\omega^2 + s^2}}\right)\,.
\end{equation}
Because $d\to 0$ at $\pm\infty$, the boundary term $F_\omega$ vanishes at both infinities, so $F_\omega'$ integrates to zero over $\mathbb R$. Equation~\eqref{eq:master} therefore reduces to
\begin{equation}\label{eq:I_s_exact}
I[h_\omega] = \int_{-\infty}^{\infty} \frac{s(x)^2}{\sqrt{\omega^2 + s(x)^2}}\,\dd x\,,
\end{equation}
yielding the static-mode lower bound $T_{h_\omega}(\omega) := \sech^2 I[h_\omega]$.

To confirm that $I[h_\omega]$ is finite (so $h_\omega\in\mathcal A_\omega$), we integrate Eq.~\eqref{eq:riccati_static} over $\mathbb R$. Since $y_\pm(\pm\infty)=0$, the derivative terms vanish and give $\int_{-\infty}^{\infty} y_+^2\,\dd x = \int_{-\infty}^{\infty} y_-^2\,\dd x = \int_{-\infty}^{\infty} V\,\dd x$. Using $s^2 \le \frac{1}{2}(y_+^2 + y_-^2)$ and $\sqrt{\omega^2 + s^2} \ge \omega$ in Eq.~\eqref{eq:I_s_exact} then yields
\begin{equation}\label{eq:I_finite}
I[h_\omega]
\le \frac{1}{\omega}\int_{-\infty}^{\infty} s(x)^2\,\dd x
\le \frac{1}{\omega}\int_{-\infty}^{\infty} V(x)\,\dd x < \infty\,.
\end{equation}
Unlike standard Visser--Boonserm choices such as $h\equiv\omega$ (which collapses exponentially as $\omega\to 0$) or over-barrier WKB (which fails inside the barrier), Eq.~\eqref{eq:I_s_exact} stays sharp in the low-frequency regime. We prove its asymptotic exactness for $s$-wave barriers next, and in Section~\ref{sec:applications} we show that it recovers the universal horizon-area law for general static black holes, including Schwarzschild and Reissner--Nordstr\"om.

\subsection{Asymptotic exactness for \texorpdfstring{$s$}{s}-wave barriers}\label{sec:swave_exact}
We now evaluate Eq.~\eqref{eq:I_s_exact} in the low-frequency limit $\omega\to 0^+$ to see whether $h_\omega$ closes the gap on $s$-wave barriers. First, we determine how $s(x)$ behaves at large $|x|$. As $x\to +\infty$, we have $\tilde\psi_0(x)\to 1$ and $\tilde\psi_0'(x)\to 0$, so the constant Wronskian $a_0=\psi_0'\tilde\psi_0-\psi_0\tilde\psi_0'$ forces $\psi_0'(x)\to a_0$ and hence $\psi_0(x)\sim a_0 x$. By symmetry, as $x\to -\infty$ we have $\psi_0(x)\to 1$ and $\tilde\psi_0(x)\sim a_0|x|$. In both asymptotic regions, Eq.~\eqref{eq:s_d} reduces to
\begin{equation}\label{eq:s_tail}
s(x) = \frac{a_0}{2\,\psi_0(x)\,\tilde\psi_0(x)} \sim \frac{1}{2|x|}
\qquad (|x|\to\infty)\,.
\end{equation}

Because $s(x)\sim 1/(2|x|)$ is not integrable at infinity, setting $\omega=0$ directly inside Eq.~\eqref{eq:I_s_exact} would diverge logarithmically. The $\omega^2$ term in the denominator acts as a natural infrared cutoff at $|x|\sim 1/(2\omega)$. To separate the barrier core from this cutoff region, we split Eq.~\eqref{eq:I_s_exact} at a large matching radius $L$ ($1\ll L\ll 1/\omega$). On the core $[-L,L]$, $s(x)$ stays bounded away from zero, so as $\omega\to 0^+$ the integrand approaches $s=\frac{1}{2}(\psi_0'/\psi_0-\tilde\psi_0'/\tilde\psi_0)$, which integrates directly to
\begin{equation}\label{eq:core_int}
\lim_{\omega\to 0^+}\int_{-L}^{L}\frac{s(x)^2}{\sqrt{\omega^2 + s(x)^2}}\,\dd x
= \int_{-L}^{L} s(x)\,\dd x
= \frac{1}{2}\ln\frac{\psi_0(L)\,\tilde\psi_0(-L)}{\tilde\psi_0(L)\,\psi_0(-L)}
= \ln(a_0 L) + o(1)
\end{equation}
as $L\to\infty$. On the two tails $\{|x|\ge L\}$, replacing $s(x)$ by $1/(2|x|)$ evaluates in closed form:
\begin{equation}\label{eq:tail_int}
2\int_{L}^{\infty}\frac{(2x)^{-2}}{\sqrt{\omega^2 + (2x)^{-2}}}\,\dd x
= \int_{L}^{\infty}\frac{\dd x}{x\sqrt{1 + (2\omega x)^2}}
= \arcsinh\!\left(\frac{1}{2\omega L}\right)
= \ln\!\left(\frac{1}{\omega L}\right) + o(1)
\end{equation}
as $\omega L\to 0^+$, using $\arcsinh z = \ln(z+\sqrt{z^2+1}) = \ln(2z) + O(z^{-2})$. Adding Eqs.~\eqref{eq:core_int} and~\eqref{eq:tail_int} cancels the arbitrary matching scale $\ln L$ and gives
\begin{equation}\label{eq:I_hw_log}
I[h_\omega] = \ln\!\left(\frac{a_0}{\omega}\right) + o(1)\,.
\end{equation}

In Appendix~\ref{app:swave}, we prove directly from $\psi''=V\psi$ that the error from replacing $s(x)$ by $1/(2|x|)$ on the tails vanishes uniformly as $\omega\to 0^+$ for any barrier $V>0$ decaying faster than $1/x^2$ ($V(x)=O(|x|^{-2-\alpha})$ for some $\alpha>0$). Using $\sech^2 I = 4e^{-2I}(1+O(e^{-2I}))$ in Eq.~\eqref{eq:I_hw_log} gives $T_{h_\omega}(\omega) = 4(\omega/a_0)^2(1+o(1))$, which reproduces the exact low-frequency transmission $T(\omega)$ (equivalently, $\etainf(\omega)=\ln(a_0/\omega)+o(1)$). Since $\etainf\le I_*\le I[h_\omega]$, the fixed-frequency gap closes completely as $\omega\to 0^+$, proving that $h_\omega$ is both asymptotically optimal and asymptotically exact:
\begin{equation}\label{eq:I_asymp}
\lim_{\omega\to 0^+}\big(I[h_\omega] - I_*(V,\omega)\big)
= \lim_{\omega\to 0^+}\big(I[h_\omega] - \etainf(\omega)\big) = 0\,,
\qquad
\lim_{\omega\to 0^+}\frac{T_{h_\omega}(\omega)}{T(\omega)} = 1\,.
\end{equation}

\subsection{Low-frequency centrifugal gap for \texorpdfstring{$l\ge 1$}{l >= 1}}\label{sec:centrifugal_gap}
For higher multipoles ($l\ge 1$), by contrast, the scale invariance of the centrifugal barrier prevents the gap from closing even as $\omega\to 0^+$. We can make this physical mechanism explicit by changing to the wavelength coordinate $u=\omega x$ and setting $\tilde\psi_\omega(u)=\psi(u/\omega)$ and $H_\omega(u)=h(u/\omega)/\omega$: the frequency $\omega$ cancels out of both the action and $\Im w$ in Eq.~\eqref{eq:Imw}, while Eq.~\eqref{eq:schr} becomes
\[
-\tilde\psi_\omega''(u) + W_\omega(u)\,\tilde\psi_\omega(u) = \tilde\psi_\omega(u)\,,
\qquad
W_\omega(u) = \frac{V_l(u/\omega)}{\omega^2}\,.
\]
Under this rescaling, an $s$-wave potential such as $2M/x^3$ rescales to $2M\omega/u^3$ and vanishes as $\omega\to 0$, whereas a centrifugal potential $V_l(x)=l(l+1)/x^2+O(x^{-3}\ln x)$ as $x\to+\infty$ stays invariant and approaches the pure centrifugal barrier $l(l+1)/u^2$.

As $\omega\to 0^+$, the subleading remainder $W_\omega(u)-l(l+1)/u^2=O(\omega u^{-3}\ln(u/\omega))$ vanishes for every $u>0$, so the rescaled wave equation reduces to the free spherical radial equation
\[
-\tilde\psi''(u) + \frac{l(l+1)}{u^2}\,\tilde\psi(u) = \tilde\psi(u)\,.
\]
For each angular momentum $l\ge 1$, its unique outgoing solution (obeying $\tilde\psi(u)\sim e^{\ii u}$ as $u\to+\infty$) is the outgoing Riccati--Hankel function $\hat h_l^{(1)}(u)$, whose intensity
\begin{equation}\label{eq:hankel_rho}
\rho_l(u) = \big|\hat h_l^{(1)}(u)\big|^2
= \sum_{k=0}^{l}\frac{(2k)!\,(l+k)!}{(k!)^2\,(l-k)!\,(2u)^{2k}}
\end{equation}
decreases strictly for all $u>0$. To apply the half-disk rotation argument of Section~\ref{sec:strict_gap}, we then restrict to the propagating region outside the turning point ($u\ge 2\sqrt{l(l+1)}$, where $l(l+1)/u^2\le 1/4$), on which $\tilde\psi_\omega$ converges in $C^1$ to $\hat h_l^{(1)}$ (Appendix~\ref{app:centrifugal}).

Just as in Section~\ref{sec:strict_gap}, $\rho_l'<0$ traps $w$ in the lower half-disk (limiting its angle change to less than $\pi$) while the free-spin rate $\Omega_\omega$ tries to rotate it by more than $\pi$. However, we cannot simply reuse Section~\ref{sec:strict_gap} directly as $\omega\to 0$: from $T_l(\omega)=\sech^2\etainf(\omega)\to 0$ we get $\etainf(\omega)\to\infty$, so the global bound $I[h]\le\etainf+1$ no longer traps $H_\omega$. Without trapping $H_\omega$ away from $0$ and $\infty$, $|\Im w|$ could shrink to zero as $\omega\to 0$ and let $w$ absorb the rotation at zero cost (as happens for $l=0$, where the potential vanishes and $\Im w\to 0$). In Appendix~\ref{app:centrifugal} we rule this out with a local buffer argument: any profile that stays outside a fixed band $[1/4,4]$ across a long interval builds up more defect than $I[h]-\etainf\le 1$ allows. Thus $H_\omega$ must stay bounded on an adjacent phase window, keeping $|\Im w|$ bounded away from zero independently of $\omega$. For every continuous $V_l\in L^1(\mathbb R)$ with $V_l(x)=l(l+1)/x^2+O(x^{-3}\ln x)$ as $x\to+\infty$ whose low-frequency transmission vanishes ($T_l(\omega)\to 0$, or equivalently $\etainf(\omega)\to\infty$, as $\omega\to 0^+$), we obtain a frequency-independent constant $\delta_l^*(V_l)>0$ such that
\begin{equation}\label{eq:centrifugal_gap}
\liminf_{\omega\to 0^+}\big(I_*(V_l,\omega) - \etainf(\omega)\big) \ge \delta_l^*(V_l) > 0\,,
\qquad
\limsup_{\omega\to 0^+}\frac{T_*(\omega)}{T_l(\omega)} \le e^{-2\delta_l^*(V_l)} < 1\,.
\end{equation}
The threshold condition $T_l(\omega)\to 0$ holds automatically for all black-hole and wormhole centrifugal barriers, specifically whenever $V_l\ge 0$ decays at $-\infty$ either rapidly enough that $(1+|x|)V_l\in L^1(-\infty,0)$ (as at a non-extremal horizon, giving $T_l(\omega)=O(\omega^{2l+2})$ as in Eq.~\eqref{eq:page_low_w}) or as a matching centrifugal tail $l(l+1)/x^2+O(|x|^{-3}\ln|x|)$ (as on a traversable wormhole, giving $T_l(\omega)=O(\omega^{4l+2})$). It simply rules out contrived $L^1$ potentials with infinitely many Fabry--P\'erot resonances accumulating at $\omega=0$.

\section{Black holes, higher spins, Hawking radiation, and wormholes}\label{sec:applications}

We now apply the framework of Sections~\ref{sec:geometry} and~\ref{sec:riccati_bound} to static black holes, higher-spin photon and graviton modes, Hawking emission, and traversable wormholes.

\subsection{Static black holes, horizon area, and \texorpdfstring{$+4M\omega$}{+4Mw} slope}
Consider a four-dimensional non-extremal, static, spherically symmetric, asymptotically flat black hole,
\begin{equation}\label{eq:static_bh}
\dd s^2 = -f_1(r)\,\dd t^2 + \frac{\dd r^2}{f_2(r)} + r^2\,\dd\Omega^2\,, \qquad r > r_H\,,
\end{equation}
where $f_1,f_2\in C^2$ are positive outside the horizon $r_H$, vanish linearly at $r_H$, and approach $1-2M/r+O(r^{-2})$ at infinity (along with their derivatives). Setting $f=\sqrt{f_1 f_2}$ and $\dd r_*=\dd r/f$, a minimally coupled massless $l=0$ scalar obeys Eq.~\eqref{eq:schr} with $V_0=(f_1 f_2)'/(2r)=f f'/r$.

To apply Section~\ref{sec:riccati_bound}, we need the two static solutions of $\dd^2\psi/\dd r_*^2=V_0\psi$. Because $\dd r/\dd r_*=f$, differentiating a second time gives $\dd^2 r/\dd r_*^2=f f'=V_0 r$, so $\psi(r)=r$ is automatically an exact static solution for every metric in Eq.~\eqref{eq:static_bh}. Normalising it to $1$ at the horizon ($r_*\to-\infty$, where $r\to r_H$ and $f\to 0$) gives $\psi_0$, and reduction of order gives the second solution $\tilde\psi_0$ and constant Wronskian $a_0$ (with tortoise derivatives):
\begin{equation}\label{eq:bh_zero}
\psi_0(r) = \frac{r}{r_H}\,, \qquad
\tilde\psi_0(r) = r\,J(r)\,, \qquad
J(r) = \int_r^{\infty}\frac{\dd r'}{r'^2\,f(r')}\,, \qquad
a_0 = \frac{1}{r_H}\,.
\end{equation}
This applies whenever $V_0>0$, covering Schwarzschild, non-extremal Reissner--Nordstr\"om, and dirty black holes obeying the dominant energy condition with $(m/r)'\le 0$~\cite{BoonsermNV2013}. Plugging Eq.~\eqref{eq:bh_zero} directly into Eqs.~\eqref{eq:s_d} and~\eqref{eq:I_s_exact} (using $\dd r_* = \dd r/f$) gives the general static black-hole bound
\begin{equation}\label{eq:bh_bound}
T_0(\omega) \ge T_{h_\omega}(\omega)
= \sech^2\!\left(\int_{r_H}^{\infty}\frac{s(r)^2}{\sqrt{\omega^2+s(r)^2}}\frac{\dd r}{f(r)}\right)\,,
\qquad
s(r) = \frac{1}{2r^2 J(r)}\,.
\end{equation}
Because $V_0$ decays as $1/r_*^3$ at infinity (faster than $1/r_*^2$) and exponentially at the horizon, we can apply the $s$-wave exactness result of Section~\ref{sec:swave_exact} directly with $a_0=1/r_H$. Substituting $a_0=1/r_H$ into Eq.~\eqref{eq:I_hw_log} and using $\sech^2 I = 4e^{-2I}(1+O(e^{-2I}))$ yields
\begin{equation}\label{eq:bh_low_w}
I[h_\omega] = \ln\!\left(\frac{1}{r_H\omega}\right) + o(1)\,,
\qquad
T_{h_\omega}(\omega) = \sech^2 I[h_\omega] = 4r_H^2\omega^2\big(1 + o(1)\big)\,,
\end{equation}
which matches the exact $s$-wave transmission $T_0(\omega)$ as $\omega\to 0^+$ by Eq.~\eqref{eq:I_asymp}.

For any spherically symmetric black hole, dropping the non-negative higher-multipole terms ($l\ge 1$) in the total massless scalar absorption cross-section and applying Eq.~\eqref{eq:bh_bound} gives
\begin{equation}\label{eq:sigma_def}
\sigma(\omega) = \frac{\pi}{\omega^2}\sum_{l=0}^{\infty}(2l+1)\,T_l(\omega)
\ge \frac{\pi}{\omega^2}\,T_0(\omega)
\ge \frac{\pi}{\omega^2}\,T_{h_\omega}(\omega) =: \sigma_{h_\omega}(\omega)\,.
\end{equation}
Inserting Eq.~\eqref{eq:bh_low_w} into $\sigma_{h_\omega}(\omega)$ cancels the factor of $\omega^2$ and recovers the universal event-horizon area~\cite{DasGibbonsMathur1997}, $\lim_{\omega\to 0^+}\sigma_{h_\omega}(\omega) = 4\pi r_H^2 = A_H$.

Going one order further in the large-$r$ expansion $s(r)=\frac{1}{2r}-\frac{M}{2r^2}+O(r^{-3})$ inside Eq.~\eqref{eq:bh_bound} shows whether the cross-section approaches the horizon area from below or from above. Isolating the $O(M/r^2)$ correction and using the variable $z=1/(2\omega r)$ reduces the next-order shift to one elementary integral (Appendix~\ref{app:swave}),
\begin{equation}\label{eq:antideriv}
M\omega\int_0^{\infty}\!\left(\frac{z^3}{(1+z^2)^{3/2}} - 1\right)\!\dd z
= M\omega\left[\frac{z^2+2}{\sqrt{1+z^2}} - z\right]_0^{\infty} = -2M\omega\,,
\end{equation}
while the horizon side contributes only at $O(\omega^2)$. Hence for every black hole in Eq.~\eqref{eq:static_bh} with $V_0>0$,
\begin{equation}\label{eq:sigma_above}
I[h_\omega] = \ln\frac{1}{r_H\omega} - 2M\omega + O\!\left(\omega^2\ln\frac{1}{\omega}\right)\,,
\qquad
\frac{\sigma_{h_\omega}(\omega)}{A_H} = 1 + 4M\omega + O\!\left(\omega^2\ln\frac{1}{\omega}\right)\,.
\end{equation}
For $M>0$, $\sigma_{h_\omega}\le\sigma$ approaches $A_H$ from above with universal slope $+4M\omega$, consistent with Sanchez's enhancement of scalar absorption~\cite{Sanchez1978} ($s$-wave peak $2.09\,A_H$ near $M\omega\approx 0.119$ on Schwarzschild). On Schwarzschild, comparing Eq.~\eqref{eq:sigma_above} with the exact low-frequency expansion of Unruh and Page~\cite{Unruh1976,Page1976} gives $I[h_\omega]-\etainf=(\pi-2)M\omega+o(M\omega)$. Because the exact $+2\pi M\omega$ cross-section slope is likewise governed by the asymptotic $-2M/r$ tail, the same linear gap holds across general static black holes in Eq.~\eqref{eq:static_bh} (as seen below for Reissner--Nordstr\"om and regular black holes).

Evaluating $J(r)$ directly for Schwarzschild ($r_+=2M$) and non-extremal Reissner--Nordstr\"om (with horizons $r_\pm=M\pm\sqrt{M^2-Q^2}$, $|Q|<M$) yields
\begin{equation}\label{eq:rn_schw_s}
s_{\mathrm{Schw}}(r) = \frac{M}{r^2\big(-\ln(1 - 2M/r)\big)}\,,
\qquad
s_{\mathrm{RN}}(r) = \frac{r_+ - r_-}{2r^2\ln\!\left(\frac{r - r_-}{r - r_+}\right)}\,.
\end{equation}
On strongly charged Reissner--Nordstr\"om ($Q=0.8M$, where $r_+=1.6M$ reduces $A_H$ to $64\%$ of the Schwarzschild area), Eq.~\eqref{eq:bh_bound} at $M\omega=0.002$ recovers $99.54\%$ of $T_0$ and gives $\sigma_{h_\omega}/A_H=1.0083$, matching the mass-only slope $1+4M\omega=1.0080$.

\begin{figure}[t]
\centering
\includegraphics[width=0.96\textwidth]{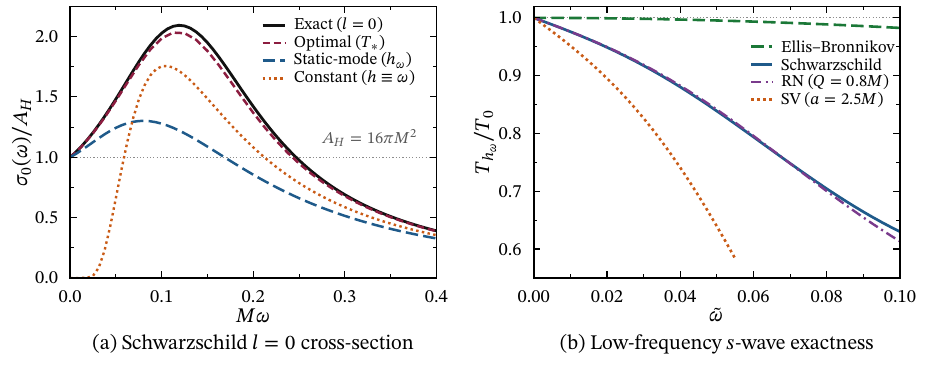}
\caption{(a)~Schwarzschild $l=0$ absorption cross-section $\sigma_0(\omega)/A_H$ comparing exact transmission with the optimal ($T_*$), static-mode ($h_\omega$), and constant ($h\equiv\omega$) bounds. (b)~Low-frequency accuracy $T_{h_\omega}/T_0\to 1$ versus dimensionless frequency $\tilde\omega$ ($\tilde\omega=a\omega$ for Ellis--Bronnikov and $\tilde\omega=M\omega$ for the massive geometries, Section~\ref{sec:hawking_wormholes}).}
\label{fig:overview}
\end{figure}

On Schwarzschild ($l=0$), strict convexity (Section~\ref{sec:convexity}) lets us compute the global optimum $T_*$ directly by damped Newton minimisation (Appendix~\ref{app:numerics}), with no local minima. Table~\ref{tab:schw_riccati} and Figure~\ref{fig:overview}(a) show the framework at work across the full frequency range. At low frequencies, where standard WKB treatments break down and the constant profile $h\equiv\omega$ collapses exponentially to zero, the closed-form static-mode bound $T_{h_\omega}$ works remarkably well and becomes asymptotically exact, already recovering $94.90\%$ of $T_0$ at $M\omega=0.02$ and $99.77\%$ at $M\omega=0.001$. Meanwhile, the accuracy ratio $T_*/T_0$ stays at least $96.19\%$ across the entire spectrum, reaching its lowest value near the barrier peak ($M\omega\approx 0.18$) and approaching $100\%$ on both sides ($99.31\%$ by $M\omega=0.40$ in Figure~\ref{fig:overview}(a), and $100\%$ as $M\omega\to 0$). That small intermediate-frequency shortfall is the finite-frequency gap of Section~\ref{sec:strict_gap} in practice. Figure~\ref{fig:profiles}(b) displays the resulting optimal profile $h_*$.

\begin{table}[!htb]
\centering\small
\caption{Schwarzschild $l=0$ ($M=1$) exact transmission $T_0$, closed-form bound $T_{h_\omega}$ from Eq.~\eqref{eq:bh_bound}, and global optimum $T_*=\sech^2 I_*$ (Appendix~\ref{app:numerics}).}
\label{tab:schw_riccati}
\vspace{4pt}
\renewcommand{\arraystretch}{1.15}
\setlength{\tabcolsep}{5.5pt}
\begin{tabular}{@{}rrrrrrrr@{}}
\toprule
 & \multicolumn{3}{c}{Action} & \multicolumn{3}{c}{Transmission} & \\
\cmidrule(lr){2-4}\cmidrule(lr){5-7}
$M\omega$ & $\etainf$ & $I[h_\omega]$ & $I_*$ & $T_0$ & $T_{h_\omega}/T_0$ & $T_*/T_0$ & $\sigma_{h_\omega}/A_H$\\
\midrule
0.200 & 0.311461 & 0.815789 & 0.368690 & $9.0894\times 10^{-1}$ & 0.6022 & 0.9632 & 0.8553\\
0.100 & 1.162624 & 1.431278 & 1.175743 & $3.2449\times 10^{-1}$ & 0.6301 & 0.9786 & 1.2779\\
0.050 & 2.090405 & 2.180824 & 2.095062 & $5.9317\times 10^{-2}$ & 0.8387 & 0.9910 & 1.2438\\
0.020 & 3.144104 & 3.170383 & 3.145719 & $7.4048\times 10^{-3}$ & 0.9490 & 0.9968 & 1.0980\\
0.010 & 3.877094 & 3.889220 & 3.877871 & $1.7143\times 10^{-3}$ & 0.9761 & 0.9984 & 1.0458\\
0.005 & 4.588455 & 4.594325 & 4.588837 & $4.1351\times 10^{-4}$ & 0.9883 & 0.9992 & 1.0217\\
0.001 & 6.211414 & 6.212562 & 6.211491 & $1.6102\times 10^{-5}$ & 0.9977 & 0.9998 & 1.0041\\
\bottomrule
\end{tabular}
\end{table}

\subsection{Higher multipoles, photons, gravitons, and centrifugal ceilings}\label{sec:higher_spin}
Real black holes also scatter and emit photons ($s_{\mathrm f}=1$, starting at $l=1$) and gravitons ($s_{\mathrm f}=2$, starting at $l=2$), which have no $s$-wave mode. On Schwarzschild, massless perturbations of integer spin $s_{\mathrm f}\in\{0,1,2\}$ (scalar, electromagnetic, and axial Regge--Wheeler modes) with $l\ge s_{\mathrm f}$ obey Eq.~\eqref{eq:schr} with
\begin{equation}\label{eq:V_ls}
V_{l,s_{\mathrm f}}(r) = \left(1 - \frac{2M}{r}\right)\left(\frac{l(l+1)}{r^2} + \frac{2M(1 - s_{\mathrm f}^2)}{r^3}\right) > 0\,.
\end{equation}
By Chandrasekhar isospectrality, polar (Zerilli) gravitational modes share the same transmission probabilities, so our $s_{\mathrm f}=2$ bounds hold for both polarisations. Every $l\ge 1$ mode lies in class~(T) and carries an inverse-square centrifugal tail, so as we proved in Section~\ref{sec:centrifugal_gap}, a permanent low-frequency gap persists. Our goal is to quantify how large that gap is and build a simple closed-form profile that comes close to the ceiling.

We first test the static-mode bound~\eqref{eq:I_s_exact} from Section~\ref{sec:riccati_bound}. For scalar multipoles ($s_{\mathrm f}=0$, $l\ge 1$), the static solutions are the Legendre functions $r P_l(r/M-1)$ and $r Q_l(r/M-1)$. For the dominant multipole $l=s_{\mathrm f}$ of every integer spin ($s_{\mathrm f}=0,1,2$), differentiating $\psi_0(r)=r^{s_{\mathrm f}+1}$ twice in the tortoise coordinate shows that it solves the static equation $\dd^2\psi/\dd r_*^2=V_{s_{\mathrm f},s_{\mathrm f}}\psi$. Just as in Eq.~\eqref{eq:bh_zero}, reduction of order gives the decaying static solution $\tilde\psi_0(r)=r^{s_{\mathrm f}+1}J_{s_{\mathrm f}}(r)$ with constant tortoise Wronskian $a_0=1$. Using Eq.~\eqref{eq:s_d}, we construct $s_{s_{\mathrm f}}(r)$ directly together with the integral defining $J_{s_{\mathrm f}}(r)$:
\begin{equation}\label{eq:s_spin}
s_{s_{\mathrm f}}(r) = \frac{1}{2\,r^{2s_{\mathrm f}+2}\,J_{s_{\mathrm f}}(r)}\,,
\qquad
J_{s_{\mathrm f}}(r) = \int_r^{\infty}\frac{\dd r'}{r'^{2s_{\mathrm f}+2}\,(1 - 2M/r')}\,.
\end{equation}
To evaluate $J_{s_{\mathrm f}}(r)$ in closed form, we substitute $t = 2M/r'$, split the integrand using the finite geometric series, and integrate term by term:
\begin{equation}\label{eq:J_spin_closed}
\begin{aligned}
J_{s_{\mathrm f}}(r)
&= \frac{1}{(2M)^{2s_{\mathrm f}+1}}\int_0^{2M/r}\frac{t^{2s_{\mathrm f}}}{1-t}\,\dd t
= \frac{1}{(2M)^{2s_{\mathrm f}+1}}\int_0^{2M/r}\!\left(\frac{1}{1-t} - \sum_{j=0}^{2s_{\mathrm f}-1} t^j\right)\dd t \\[4pt]
&= \frac{1}{(2M)^{2s_{\mathrm f}+1}}\!\left[-\ln\!\left(1 - \frac{2M}{r}\right)
- \sum_{k=1}^{2s_{\mathrm f}}\frac{1}{k}\!\left(\frac{2M}{r}\right)^k\right]\,.
\end{aligned}
\end{equation}
For $s_{\mathrm f}=0$, the sum is empty and Eq.~\eqref{eq:s_spin} reduces to $s_{\mathrm{Schw}}(r)$ in Eq.~\eqref{eq:rn_schw_s}.
Matching the core and tail integrals (Appendix~\ref{app:swave}) and dividing by the exact Starobinsky--Unruh--Page low-frequency formulas~\cite{Starobinsky1973,Unruh1976,Page1976} gives a spin-independent ratio across all scalar $l\ge 0$ and dominant photon ($l=1$) and graviton ($l=2$) modes:
\begin{equation}\label{eq:l_ratio_exact}
C_l := \lim_{M\omega\to 0^+}\frac{T_{h_\omega}(\omega)}{T_{l,s_{\mathrm f}}(\omega)}
= \frac{[(2l+1)!!]^2}{(2l+1)^{2l+2}}\,,
\end{equation}
so $C_0=1$ (the $s$-wave mode saturates the bound asymptotically), $C_1=1/9\approx 0.1111$, and $C_2=9/625=0.0144$. Thus $h_\omega$ already captures the exact $(M\omega)^{2l+2}$ threshold scaling, but loses a factor of $9$ on photons and roughly $70$ on gravitons. Even though $h_\omega$ is not the same as the optimal profile $h_*$, we already know from Section~\ref{sec:centrifugal_gap} that for higher multipoles no auxiliary function can saturate the bound.

We can actually do better by constructing an auxiliary function that combines the strengths of both $h_{\mathrm{WKB}}$ and $h_\omega$ for higher multipoles. This prefactor loss occurs outside the turning point: inside the barrier ($r\ll\sqrt{l(l+1)}/\omega$), $h_\omega$ tracks the static mode accurately, whereas outside the turning point $h_\omega=\sqrt{\omega^2+y_+y_-}$ stays \emph{above} $\omega$ instead of dropping \emph{below} $\omega$ along the WKB curve $\sqrt{\omega^2-V}$. Combining $h_\omega$ inside the barrier and WKB outside the turning point gives a parameter-free matched profile:
\begin{equation}\label{eq:h_match}
h_{\mathrm{match}}(r)^2 = \omega^2 - V_{l,s_{\mathrm f}}(r)
+ \big(y_+(r)\,y_-(r) + V_{l,s_{\mathrm f}}(r)\big)\,e^{-(\omega r)^2/(l(l+1))}\,.
\end{equation}
On Schwarzschild, we can verify directly that $h_{\mathrm{match}}$ is strictly positive and admissible for every higher-multipole mode ($s_{\mathrm f}\in\{0,1,2\}$, $l\ge\max(1,s_{\mathrm f})$) and every $\omega>0$. From Eq.~\eqref{eq:V_ls}, $0<V_{l,s_{\mathrm f}}(r)<l(l+1)/r^2$ outside the horizon. Setting $t=(\omega r)^2/(l(l+1))>0$ and using $y_+y_->0$ and $1-e^{-t}<t$ gives
\begin{equation}\label{eq:h_match_pos}
\frac{h_{\mathrm{match}}(r)^2}{\omega^2}
> 1 - \frac{V_{l,s_{\mathrm f}}(r)}{\omega^2}\big(1 - e^{-t}\big)
> 1 - \frac{1 - e^{-t}}{t} > 0
\end{equation}
everywhere outside the horizon, so $h_{\mathrm{match}}$ is well defined. It is smooth on $(2M,\infty)$ and approaches $\omega$ rapidly at both tortoise infinities (exponentially near the horizon and as $1/r_*^2$ at infinity), so $I[h_{\mathrm{match}}]$ is finite and $h_{\mathrm{match}}\in\mathcal A_\omega$.

\begin{figure}[!t]
\centering
\includegraphics[width=0.96\textwidth]{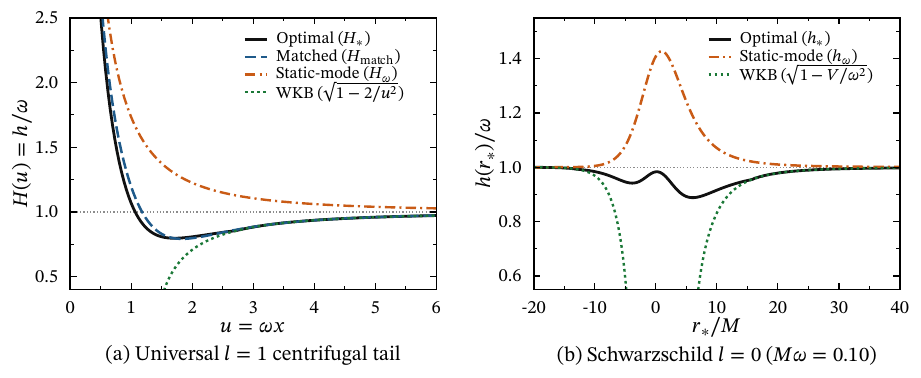}
\caption{Structure of the global minimiser. (a)~On $V_1(u)=2/u^2$, $H_*(u)$ bridges the static interior scale to the outer WKB branch, and $H_{\mathrm{match}}(u)$ nearly overlaps $H_*(u)$. (b)~On Schwarzschild $l=0$ ($M\omega=0.10$), $h_*(r_*)$ follows WKB on both propagating tails with a smooth central bulge across the barrier.}
\label{fig:profiles}
\end{figure}

At finite frequencies, $h_{\mathrm{match}}$ improves on $h_\omega$ by roughly a factor of $8$ for photons and $50$ for gravitons (Table~\ref{tab:higher_spin}). Because $h_{\mathrm{match}}$ agrees with $h_\omega$ in the core ($\omega r\ll 1$), their difference lives on the outer tail $V_l(u)=l(l+1)/u^2$. Integrating that outer tail numerically gives
\begin{equation}\label{eq:h_match_limits}
\lim_{M\omega\to 0^+}\frac{T_{\mathrm{match}}(\omega)}{T_{l,s_{\mathrm f}}(\omega)}
\approx \begin{cases}
0.8660 & (l=1:\text{ scalar and photon})\,, \\
0.7269 & (l=2:\text{ scalar and graviton})\,.
\end{cases}
\end{equation}
To estimate the ceilings of Eq.~\eqref{eq:centrifugal_gap} numerically, we minimise our convex functional on the centrifugal tail $V_l(u)=l(l+1)/u^2$ (Appendix~\ref{app:numerics}), obtaining finite-domain estimates consistent with full Schwarzschild runs:
\begin{equation}\label{eq:centrifugal_ceilings}
\left.\frac{T_*(\omega)}{T_{l,s_{\mathrm f}}(\omega)}\right|_{M\omega\to 0^+}
\approx \begin{cases}
0.8847 \pm 0.0004 & (l=1,\;\delta_1^{\mathrm{opt}}=0.0613)\,, \\
0.8102 \pm 0.0007 & (l=2,\;\delta_2^{\mathrm{opt}}=0.1053)\,, \\
0.7567 \pm 0.0008 & (l=3,\;\delta_3^{\mathrm{opt}}=0.1394)\,.
\end{cases}
\end{equation}
Thus our closed-form profile $h_{\mathrm{match}}$ already captures $97.9\%$ of the estimated ceiling for $l=1$ and $89.7\%$ for $l=2$ (Figure~\ref{fig:profiles}(a)). For higher-multipole applications, this $11\%$--$24\%$ low-frequency shortfall is intrinsic to the single-function bound. Just above the barrier peak, over-barrier WKB still diverges as $\omega^2$ approaches $V_{\max}$ and stays weaker than $h_{\mathrm{match}}$ (for example, on photons at $M\omega=0.273$, $h_{\mathrm{match}}$ captures $30.1\%$ of exact transmission versus $3.7\%$ for WKB). In practice, we recommend $h_{\mathrm{match}}$ below the barrier peak and $\max(T_{\mathrm{match}},T_{\mathrm{WKB}})$ above it. The crossover occurs near $M\omega\approx 0.281$ for photons ($\sqrt{V_{\max}}\approx 0.272$) and $M\omega\approx 0.391$ for gravitons ($\sqrt{V_{\max}}\approx 0.389$).

\begin{table}[!tb]
\centering\footnotesize
\caption{Schwarzschild ($M=1$) higher-multipole and higher-spin bounds comparing $h_\omega$ with $h_{\mathrm{match}}$ from Eq.~\eqref{eq:h_match} ($T_{\mathrm{match}}\equiv T_{h_{\mathrm{match}}}$).}
\label{tab:higher_spin}
\vspace{4pt}
\renewcommand{\arraystretch}{1.12}
\setlength{\tabcolsep}{5pt}
\begin{tabular}{@{}lrrrrrrr@{}}
\toprule
 & & \multicolumn{2}{c}{Action} & \multicolumn{3}{c}{Transmission} & \\
\cmidrule(lr){3-4}\cmidrule(lr){5-7}
Mode & $M\omega$ & $\etainf$ & $I[h_\omega]$ & $T_{l,s_{\mathrm f}}$ & $T_{h_\omega}/T_{l,s_{\mathrm f}}$ & $T_{\mathrm{match}}/T_{l,s_{\mathrm f}}$ & $\min(h_{\mathrm{match}}^2/\omega^2)$\\
\midrule
Scalar ($s_{\mathrm f}=0,l=1$) & 0.10 & 4.508100 & 5.797517 & $4.8559\times 10^{-4}$ & 0.0759 & 0.7573 & 0.6464\\
                               & 0.05 & 6.187352 & 7.355215 & $1.6896\times 10^{-5}$ & 0.0967 & 0.8403 & 0.6359\\
                               & 0.02 & 8.157305 & 9.279996 & $3.2864\times 10^{-7}$ & 0.1059 & 0.8596 & 0.6302\\
                               & 0.01 & 9.581869 & 10.692168 & $1.9026\times 10^{-8}$ & 0.1085 & 0.8631 & 0.6284\\
\midrule
Photon ($s_{\mathrm f}=1,l=1$) & 0.10 & 3.806032 & 5.112495 & $1.9758\times 10^{-3}$ & 0.0734 & 0.7190 & 0.6644\\
                               & 0.05 & 5.490955 & 6.661638 & $6.8024\times 10^{-5}$ & 0.0962 & 0.8296 & 0.6455\\
                               & 0.02 & 7.463423 & 8.586413 & $1.3165\times 10^{-6}$ & 0.1058 & 0.8569 & 0.6342\\
                               & 0.01 & 8.888497 & 9.998860 & $7.6139\times 10^{-8}$ & 0.1085 & 0.8619 & 0.6304\\
\midrule
Graviton ($s_{\mathrm f}=2,l=2$) & 0.20 & 4.217824 & 6.922482 & $8.6759\times 10^{-4}$ & 0.0045 & 0.3051 & 0.6923\\
                                 & 0.10 & 7.042474 & 9.339446 & $3.0552\times 10^{-6}$ & 0.0101 & 0.5824 & 0.6604\\
                                 & 0.05 & 9.409198 & 11.596457 & $2.6874\times 10^{-8}$ & 0.0126 & 0.6762 & 0.6438\\
                                 & 0.02 & 12.293124 & 14.437228 & $8.4021\times 10^{-11}$ & 0.0137 & 0.7099 & 0.6335\\
\bottomrule
\end{tabular}
\end{table}

\subsection{Hawking radiation and traversable wormholes}\label{sec:hawking_wormholes}
Hawking emission weights the greybody factor by the thermal Planck factor. For the Schwarzschild $l=0$ mode, the resulting emission spectrum peaks at intermediate frequencies (near $M\omega\approx 0.09$ for the particle flux and $M\omega\approx 0.12$ for the luminosity), overlapping the band where the fixed-frequency gap of Section~\ref{sec:strict_gap} is largest. This gives a direct physical test of how much the gap matters in practice. Inserting the Schwarzschild $l=0$ greybody factor into the Hawking particle flux and luminosity,
\begin{equation}\label{eq:hawking}
\frac{\dd N_0}{\dd t} = \frac{1}{2\pi}\int_0^{\infty}\frac{T_0(\omega)}{e^{8\pi M\omega}-1}\,\dd\omega\,,
\qquad
P_0 = \frac{1}{2\pi}\int_0^{\infty}\frac{\omega\,T_0(\omega)}{e^{8\pi M\omega}-1}\,\dd\omega\,,
\end{equation}
gives the values in Table~\ref{tab:hawking}. As a cross-check, summing our exact scalar luminosities over $l=0$ through $3$ gives $M^2 P_{\mathrm{tot}}=7.437\times 10^{-5}$, within $0.04\%$ of the standard benchmark $7.44\times 10^{-5}$~\cite{Page1976,Elster1983,TCH1998}. The optimal bound $T_*$ recovers $97.9\%$ of the $l=0$ flux and $97.4\%$ of the luminosity, whereas $h\equiv\omega$ and $h_\omega$ lose $24\%$--$36\%$ of the integrated flux and luminosity.

\begin{table}[!htb]
\centering\small
\caption{Schwarzschild $l=0$ massless scalar Hawking flux and luminosity ($M=1$, Appendix~\ref{app:numerics}).}
\label{tab:hawking}
\vspace{4pt}
\renewcommand{\arraystretch}{1.15}
\setlength{\tabcolsep}{8pt}
\begin{tabular}{@{}lrrrr@{}}
\toprule
 & \multicolumn{2}{c}{Particle flux} & \multicolumn{2}{c}{Luminosity} \\
\cmidrule(lr){2-3}\cmidrule(lr){4-5}
Method & $M\,\dd N_0/\dd t$ & \% of exact & $M^2 P_0$ & \% of exact\\
\midrule
Exact $l=0$ scalar     & $6.362\times 10^{-4}$ & 100.0\% & $6.700\times 10^{-5}$ & 100.0\%\\
Optimal ($T_*$)        & $6.227\times 10^{-4}$ &  97.9\% & $6.526\times 10^{-5}$ &  97.4\%\\
Constant ($h\equiv\omega$) & $4.341\times 10^{-4}$ &  68.2\% & $5.106\times 10^{-5}$ &  76.2\%\\
Static-mode ($h_\omega$)   & $4.384\times 10^{-4}$ &  68.9\% & $4.294\times 10^{-5}$ &  64.1\%\\
\bottomrule
\end{tabular}
\end{table}

Finally, to test our static-mode bound beyond standard event horizons (where WKB approximations break down near regular black-hole or wormhole transitions~\cite{Lutfuoglu2026}), we apply Section~\ref{sec:riccati_bound} to the Simpson--Visser black-bounce metric~\cite{SimpsonVisser2019}, with $f(r)=1-2M/R(r)$ and areal radius $R(r)=\sqrt{r^2+a^2}$. Its $l=0$ potential is strictly positive outside $r_H=\sqrt{4M^2-a^2}$ on the regular black-hole branch ($0<a<2M$) and on all of $\mathbb R$ on the traversable wormhole branch ($a>2M$, with $M=0$ being Ellis--Bronnikov). In every branch, $\psi(r)=R(r)$ is an exact static solution, $V_0$ decays faster than $1/r_*^2$, and the reduction-of-order integral $\int\dd r/(R^2 f)$ is elementary. For the Ellis--Bronnikov wormhole ($M=0$), this gives
\begin{equation}\label{eq:eb_s}
s_{\mathrm{EB}}(r) = \frac{\pi a}{2(r^2+a^2)\big(\frac{\pi^2}{4}-\arctan^2(r/a)\big)}\,.
\end{equation}

Figure~\ref{fig:overview}(b) confirms $T_{h_\omega}/T_0\to 1$ across all four geometries. At low frequency ($M\omega=0.002$ or $a\omega=0.002$), the three Simpson--Visser branches behave as predicted:
\begin{itemize}
\item \emph{Regular black hole ($M=1,a=1.5$):} $h_\omega$ recovers $99.54\%$ of exact transmission and gives $\sigma_{h_\omega}/A_H=1.0085$, matching $1+4M\omega=1.0080$ with $A_H=16\pi M^2$ (since the metric falls into Eq.~\eqref{eq:static_bh} in areal radius $R$).
\item \emph{Ellis--Bronnikov wormhole ($M=0,a=1$):} with zero mass, the linear error disappears and $h_\omega$ reaches $99.9992\%$ of exact transmission.
\item \emph{Massive wormhole ($M=1,a=2.5$):} both asymptotic ends behave as $f=1-2M/|r|+O(r^{-2})$, doubling the $-2M\omega$ shift in Eq.~\eqref{eq:antideriv} to $-4M\omega$. We obtain $T_{h_\omega}/T_0=0.9908$ and $(I-\etainf)/\omega\approx 2.32$, matching $2(\pi-2)M\approx 2.28$.
\end{itemize}

\section{Conclusions}\label{sec:conclusions}

In this paper we solved the variational problem of the Visser--Boonserm bound and established the main properties of this framework. Setting $u = \ln h$, we proved that the variational functional is strictly convex and has a unique global minimiser for smooth integrable potentials. Because there are no local minima, numerical optimisation converges directly to the global optimum.

We also determined when the bound can and cannot be saturated. At any positive frequency, gravitational potentials with infinite tails trap the reflection wave in half of the unit disk, so no auxiliary function can saturate the bound. As the frequency goes to zero, the behaviour splits depending on $l$. For $s$-wave barriers ($l=0$), the gap vanishes and our static-mode profile becomes asymptotically exact, recovering the horizon area of static black holes with slope $+4M\omega$. For higher multipoles ($l\ge 1$, including photons and gravitons), the bound cannot be saturated at either finite or vanishing frequency. We quantified this limit numerically and built a closed-form profile that comes close to the ceilings. These results settle the optimality and saturation questions raised by Boonserm and Visser.

Looking ahead, this framework can be extended to Kerr black holes, Dirac fields, and potentials with negative wells or zero-energy bound states. Beating the $l\ge 1$ ceilings proved here requires moving beyond one real auxiliary function, for example through Miller--Good transformations~\cite{BoonsermVisser2009MG}, compound bounds~\cite{Compound2012}, or complex auxiliary functions~\cite{BoonsermThesis}.

\section*{Data availability and competing interests}
The standalone Python~3 scripts and figure-generation code supporting all numerical tables and figures are publicly available at \url{https://github.com/fazy1729/visser-boonserm-greybody-bounds} and permanently archived on Zenodo (\doi{10.5281/zenodo.25768061}). This research received no external funding, and the author declares no competing interests.

\section*{AI use disclosure}
Google Gemini~4 Neon was used to help improve the clarity and presentation of the arguments, check consistency across the manuscript, and organise the accompanying Python scripts. It was directed by the author's handwritten derivations, manuscript drafts, and specific revision instructions. All mathematical proofs were derived by the author on paper, and all numerical outputs and text revisions were checked by the author, who takes full responsibility for the content of the paper and code.

\appendix
\section{Proofs of the main results}\label{app:proofs}

\subsection{Strict convexity, uniqueness, and regularity of the global minimiser}\label{app:convexity}

Let $BV_{\ln\omega}(\mathbb R)$ be the space of locally integrable functions with finite total variation and limits $u(\pm\infty)=\ln\omega$. Extending $I[e^u]$ to $BV_{\ln\omega}(\mathbb R)$ adds the cost of any jumps or singular variation:
\begin{equation}\label{eq:I_BV}
\bar I[u] = \frac{1}{2}\int_{-\infty}^{\infty}\sqrt{(u'(x))^2 + G(x,u(x))^2}\,\dd x
+ \frac{1}{2}\,|D^s u|(\mathbb R)\,,
\end{equation}
where $u'$ is the absolutely continuous derivative and $|D^s u|(\mathbb R)$ is the singular part of the total variation. At this stage we allow jumps and singular variation in general. In Step~3 we will prove that $D^s u_* = 0$, so that $\bar I[u_*]$ reduces back to our original functional $I[e^{u_*}]$.

\medskip\noindent\emph{Step 1: Existence and uniqueness.}
Since $I_*(V,\omega)\le I[h\equiv\omega]=\frac{1}{2\omega}\int_{-\infty}^{\infty}|V(x)|\,\dd x<\infty$, any minimising sequence $h_n=e^{u_n}\in\mathcal A_\omega$ satisfies $I[h_n]\le K_0$ for some finite constant $K_0$. Because $2\theta_n = \sqrt{(u_n')^2 + G(x,u_n)^2}$, we have $|u_n'| \le 2\theta_n$. Integrating over $\mathbb R$ and using $\int_{-\infty}^{\infty}\theta_n\,\dd x = I[h_n] \le K_0$ bounds the total variation, and since $u_n(-\infty)=\ln\omega$, it also bounds $u_n$ uniformly:
\begin{equation}\label{eq:app_tv}
|u_n(x) - \ln\omega| \le 2K_0\,,
\qquad
\operatorname{TV}(u_n) = \int_{-\infty}^{\infty}|u_n'(t)|\,\dd t \le 2K_0\,.
\end{equation}

By Helly's theorem and Reshetnyak's lower semicontinuity theorem (Ambrosio, Fusco, and Pallara~\cite{AFP2000}, Theorems~2.38 and~3.23), the uniform bounds~\eqref{eq:app_tv} ensure that a subsequence converges to a limit $u_*$ with $\bar I[u_*]\le I_*(V,\omega)$. Since $V(\pm\infty)=0$, we have $G(x,u_*) \to |\omega^2 e^{-u_*(\pm\infty)} - e^{u_*(\pm\infty)}|$ as $x\to\pm\infty$. For $\bar I[u_*]$ to remain finite, this limit must vanish, which forces $u_*(\pm\infty)=\ln\omega$ and therefore $u_*\in BV_{\ln\omega}(\mathbb R)$. Conversely, approximating any $v\in BV_{\ln\omega}(\mathbb R)$ by smooth profiles equal to $\ln\omega$ outside large $[-R,R]$ and applying Reshetnyak's continuity theorem (Theorem~2.39 of~\cite{AFP2000}) shows that $\inf_{BV_{\ln\omega}}\bar I = I_*(V,\omega)$, so $u_*$ minimises $\bar I$ over all of $BV_{\ln\omega}(\mathbb R)$ with $\bar I[u_*]=I_*(V,\omega)$.

We are now ready to prove strict convexity and uniqueness. Suppose $u_1,u_2\in BV_{\ln\omega}(\mathbb R)$ differ on a set $E$ of positive measure, and set $u_\lambda=\lambda u_1+(1-\lambda)u_2$ for $\lambda\in(0,1)$. Strict convexity of $G(x,\cdot)$ and Minkowski's inequality in $\mathbb R^2$ give
\[
\sqrt{(u_\lambda')^2 + G(x,u_\lambda)^2}
\le \lambda\sqrt{(u_1')^2 + G(x,u_1)^2} + (1-\lambda)\sqrt{(u_2')^2 + G(x,u_2)^2}\,,
\]
with strict inequality on $E$. Combining this with subadditivity of $|D^s u|$ gives $\bar I[u_\lambda]<\lambda\bar I[u_1]+(1-\lambda)\bar I[u_2]$, so $\bar I$ is strictly convex. In particular, if $u_1$ and $u_2$ were two distinct global minimisers with value $I_*$, taking $\lambda=\frac{1}{2}$ would give $\bar I[\frac{1}{2}(u_1+u_2)] < I_*$, contradicting the minimality of $I_*$, so $u_*$ is unique.

\medskip\noindent\emph{Step 2: Regularisation and Lipschitz dual momentum.}
Because the integrand $\sqrt{(u')^2 + G^2}$ grows linearly with $|u'|$ and is non-differentiable where $u'=g=0$, we cannot apply the classical Euler--Lagrange equation directly to $u_*$. Because a bounded-variation function has at most countably many jump points, almost every $R>0$ avoids them at both endpoints. We pick such an $R>0$ (so $u_*$ is continuous at $\pm R$) and minimise the regularised functional
\[
J_\varepsilon[u] = \int_{-R}^R L_\varepsilon(x, u, u')\,\dd x\,,
\qquad
L_\varepsilon(x, u, p) = \frac{1}{2}\sqrt{p^2 + g(x,e^u)^2 + \varepsilon^2} + \frac{\varepsilon}{2}\,p^2\,,
\]
over functions with finite $\int_{-R}^R (u')^2\,\dd x$ and boundary values $u(\pm R) = u_*(\pm R)$ ($\varepsilon > 0$). Strict convexity yields a unique regularised minimiser $u_\varepsilon$, which stays uniformly bounded by a constant $|u_\varepsilon|\le M_0$ independent of $\varepsilon$ (by comparing $J_\varepsilon[u_\varepsilon]$ with the straight line connecting $u_*(-R)$ and $u_*(R)$).

Writing $q_\varepsilon := u_\varepsilon' / \sqrt{(u_\varepsilon')^2 + g^2 + \varepsilon^2}$, the canonical momentum $\xi_\varepsilon := 2\,\partial_p L_\varepsilon(x,u_\varepsilon,u_\varepsilon')$ is $\xi_\varepsilon = q_\varepsilon + 2\varepsilon u_\varepsilon'$. The Euler--Lagrange equation $\frac{\dd}{\dd x}(\partial_p L_\varepsilon) = \partial_u L_\varepsilon$ implies that $\xi_\varepsilon$ is Lipschitz on $[-R,R]$ and obeys
\[
\xi_\varepsilon' = \frac{g\,\partial_u g}{\sqrt{(u_\varepsilon')^2 + g^2 + \varepsilon^2}}
= \frac{g}{\sqrt{g^2 + \varepsilon^2}}\,\sqrt{1 - q_\varepsilon^2}\,\partial_u g
\qquad\text{a.e.},
\]
where we used the algebraic identity $\sqrt{1 - q_\varepsilon^2} = \sqrt{g^2 + \varepsilon^2}/\sqrt{(u_\varepsilon')^2 + g^2 + \varepsilon^2}$. Because $V$ is continuous (hence bounded) on $[-R,R]$ and $|u_\varepsilon|\le M_0$, the derivative $\partial_u g = -(\omega^2-V)e^{-u}-e^u$ is bounded on the rectangle $[-R,R]\times[-M_0,M_0]$ by a constant $C_0$ independent of $\varepsilon$, so $|\xi_\varepsilon'| \le C_0\sqrt{1 - q_\varepsilon^2} \le C_0$.

To show that $u_\varepsilon\to u_*$, we cannot plug $u_*$ directly into $J_\varepsilon$ because $\int(u_*')^2\,\dd x$ may be infinite if $u_*$ has jumps. Instead, we compare $J_\varepsilon[u_\varepsilon]\le J_\varepsilon[v_\delta]$ against smooth approximations $v_\delta$ of $u_*$ matched linearly to $u_*(\pm R)$ at the endpoints. Holding $\delta>0$ fixed and sending $\varepsilon\to 0$ first removes the quadratic penalty, and then sending $\delta\to 0$ by Reshetnyak's continuity theorem (Theorem~2.39 of~\cite{AFP2000}) shows that the regularised minimum cannot exceed $\bar I_{(-R,R)}[u_*]$. By $BV$ compactness, lower semicontinuity, and uniqueness of $u_*$, it follows that $u_\varepsilon\to u_*$ in $L^1(-R,R)$, the local energies converge, and the quadratic penalty $\varepsilon\int_{-R}^R (u_\varepsilon')^2\,\dd x$ vanishes.

Since $|\xi_\varepsilon'|\le C_0$ uniformly in $\varepsilon$, the Arzel\`a--Ascoli theorem gives a subsequence converging uniformly on $[-R,R]$ to a $C_0$-Lipschitz limit $\xi_*$. Because $\varepsilon\int_{-R}^R (u_\varepsilon')^2\,\dd x\to 0$, the extra term $2\varepsilon u_\varepsilon'$ vanishes in $L^2(-R,R)$, so $q_\varepsilon\to\xi_*$ in $L^2$ (and almost everywhere along a subsequence), which keeps $|\xi_*|\le 1$. Passing to the limit in the Euler--Lagrange bound gives
\begin{equation}\label{eq:app_xiprime}
|\xi_*'(x)| \le C_0\sqrt{1 - \xi_*(x)^2}
\end{equation}
almost everywhere on $(-R,R)$.

Finally, to link $\xi_*$ back to $u_*'$ and $D^s u_*$ without assuming $u_\varepsilon'$ converges everywhere, we split the square-root integrand into its slope and potential parts:
\[
\sqrt{(u_\varepsilon')^2 + g^2 + \varepsilon^2}
= q_\varepsilon u_\varepsilon' + \sqrt{(1 - q_\varepsilon^2)(g^2 + \varepsilon^2)}\,.
\]
We integrate this identity over any subinterval $(a,b)\subset(-R,R)$ where the local energy converges and $u_\varepsilon$ converges at the endpoints. Replacing $q_\varepsilon$ by $\xi_\varepsilon - 2\varepsilon u_\varepsilon'$ (the $2\varepsilon(u_\varepsilon')^2$ piece integrates to zero as $\varepsilon\to 0$) and integrating $\xi_\varepsilon u_\varepsilon'$ by parts moves the derivative from $u_\varepsilon$ onto the smooth momentum $\xi_\varepsilon$. Sending $\varepsilon\to 0$ gives
\[
\int_a^b \sqrt{(u_*')^2 + G(x,u_*)^2}\,\dd x + |D^s u_*|(a,b)
= \int_a^b \Big(\xi_* u_*' + \sqrt{1-\xi_*^2}\,G(x,u_*)\Big)\,\dd x
+ \int_a^b \xi_*\,\dd(D^s u_*)\,.
\]
By Cauchy--Schwarz on the first integral and $|\xi_*|\le 1$ on the second, neither term on the right can exceed its counterpart on the left. Equality of the totals therefore forces equality in both terms, giving
\begin{equation}\label{eq:app_dual_eq}
\sqrt{1-\xi_*^2}\,u_*' = \xi_*\,G(x,u_*)\,,
\qquad
\xi_* = \frac{\dd(D^s u_*)}{\dd|D^s u_*|} \in \{-1,+1\}\,,
\end{equation}
almost everywhere with respect to Lebesgue measure and $|D^s u_*|$, respectively.

\medskip\noindent\emph{Step 3: Continuity, zero singular part, and $C^2$ regularity.}
We now show that $u_*$ cannot form jumps or singular derivatives, so it stays inside the original admissible class $\mathcal A_\omega$. From Eq.~\eqref{eq:app_dual_eq}, any singular part of $u_*$ can only live on the contact set $\mathcal C := \{x\in(-R,R) : |\xi_*(x)| = 1\}$, where $\sqrt{1-\xi_*^2}$ vanishes. Introducing the angle $\vartheta := \arccos\xi_*$, the bound~\eqref{eq:app_xiprime} implies $|\vartheta'| \le C_0$ almost everywhere (checked by differentiating $\arccos((1-\delta)\xi_*)$ and sending $\delta\to 0^+$), so $\vartheta$ is $C_0$-Lipschitz. At any point $x_0\in\mathcal C$, we have $\sin\vartheta(x_0) = 0$ and therefore
\begin{equation}\label{eq:contact_lin}
\sqrt{1 - \xi_*(x)^2} = \sin\vartheta(x) \le C_0\,|x - x_0|\,.
\end{equation}
Because $u_*$ has finite total variation, its one-sided limits $u_*(x_0^\pm)$ exist everywhere. If $G(x_0,\cdot)$ stayed strictly positive (say equal to $c>0$) at either one-sided limit, then Eqs.~\eqref{eq:app_dual_eq} and~\eqref{eq:contact_lin} would force $|u_*'(x)| \ge c/(2C_0\,|x - x_0|)$ on that side of $x_0$, whose integral diverges and contradicts finite total variation ($\operatorname{TV}(u_*)\le 2K_0$). Thus $G$ must vanish at both one-sided limits for every $x_0\in\mathcal C$. Inside the barrier ($V\ge\omega^2$), $G$ never vanishes, so $\mathcal C$ lies strictly in the propagating region $\{V<\omega^2\}$. There $G(x_0,\cdot)$ has the unique zero $u_{\mathrm{WKB}}(x_0) = \frac{1}{2}\ln(\omega^2 - V(x_0))$, forcing both one-sided limits to equal $u_{\mathrm{WKB}}(x_0)$. Hence $u_*$ cannot jump anywhere and is continuous on all of $\mathbb R$.

Continuity eliminates jumps, but a bounded-variation function could still carry a continuous singular (Cantor-type) derivative inside $\mathcal C$. When $V\in C^1(\mathbb R)$, the WKB profile $u_{\mathrm{WKB}}$ is $C^1$ on $\{V<\omega^2\}$, so the continuous difference $v := u_* - u_{\mathrm{WKB}}$ has the same singular derivative ($D^s v = D^s u_*$) and vanishes on $\mathcal C$. By the $BV$ coarea formula (Theorem~3.40 of~\cite{AFP2000}), $|Dv|(\{v=0\}) = 0$. Since $D^s u_*$ is supported inside $\mathcal C\subset\{v=0\}$, it vanishes. This proves that $h_* = e^{u_*}$ belongs to the original admissible class $\mathcal A_\omega$ and attains the true minimum in Eq.~\eqref{eq:BV_min}.

Finally, wherever $g\ne 0$ we have $G(x,u_*) > 0$ and thus $|\xi_*| < 1$ strictly, so Eq.~\eqref{eq:app_dual_eq} can be solved directly for the slope:
\[
u_*'(x) = \frac{\xi_*(x)\,G\big(x,u_*(x)\big)}{\sqrt{1 - \xi_*(x)^2}}\,.
\]
Because $\xi_*$ and $u_*$ are continuous, $u_*'$ is continuous on $\{g\ne 0\}$, so $u_*$ is $C^1$ there. Passing $\varepsilon\to 0$ in the Step~2 Euler--Lagrange equation then shows that $\xi_*$ is also $C^1$ on $\{g\ne 0\}$. For $V\in C^1(\mathbb R)$, the right-hand side above is $C^1$, so both $u_*$ and $h_* = e^{u_*}$ are $C^2$. Therefore, on $\{g\ne 0\}$ (including everywhere inside the barrier $V\ge\omega^2$), $h_*$ is a classical $C^2$ solution of the Euler--Lagrange equation $\mu' = \Omega$, whereas on $\{g=0\}$ it coincides directly with the WKB profile $h_* = \sqrt{\omega^2 - V}$.

\subsection{Appell tail monotonicity and tortoise-coordinate verification}\label{app:appell}

To apply the uniform-gap argument of Section~\ref{sec:strict_gap} to black holes and wormholes, we show that $\rho'(x) < 0$ for all sufficiently large $x$ across two smooth tail classes~(T) on $[x_0,\infty)$:
\begin{align*}
\text{(i) Power-law ($c>0$, $p>1$):}\quad
& V(x)=cx^{-p}(1+o(1))\,,\quad V'(x)=-cpx^{-p-1}(1+o(1))\,,\\
& V''(x)=O(x^{-p-2})\,,\quad V'''(x)=O(x^{-p-3})\,,\\
\text{(ii) Exponential ($c,\nu>0$):}\quad
& V(x)=ce^{-\nu x}(1+o(1))\,,\quad V'(x)=-\nu ce^{-\nu x}(1+o(1))\,.
\end{align*}

\medskip\noindent\emph{Step 1: Appell--Volterra monotonicity.}
Differentiating $\rho=\bar\psi\psi$ three times via Eq.~\eqref{eq:schr} eliminates the phases and yields the Appell equation $\rho'''+4\omega^2\rho'=4V\rho'+2V'\rho$, with asymptotic conditions $\rho(+\infty)=1$ and $\rho'(+\infty)=\rho''(+\infty)=0$. Inverting the constant-coefficient operator $\dd^2/\dd x^2+4\omega^2$ converts this into the Volterra integral equation
\begin{equation}\label{eq:appell_volterra}
\rho'(x) = \frac{1}{\omega}\int_x^{\infty}\sin\big(2\omega(t-x)\big)\,\big(V'(t)\rho(t) + 2V(t)\rho'(t)\big)\,\dd t\,.
\end{equation}
Choose $x_1\ge x_0$ large enough that $\rho\le 2$ and $\frac{2}{\omega}\int_{x_1}^\infty|V|\,\dd t\le\frac{1}{2}$. Then $\rho'<0$ for all large $x$ in both classes:
\begin{itemize}
\item \emph{Power-law:} Eq.~\eqref{eq:appell_volterra} immediately gives $|\rho'|=O(x^{-p})$. Integrating the $V'\rho$ term by parts twice shows its leading contribution is $\frac{V'(x)}{2\omega^2}(1+o(1))=O(x^{-p-1})$, while feeding $|\rho'|=O(x^{-p})$ back into the $2V\rho'$ term improves its decay by a factor $x^{-(p-1)}$ at each iteration until it falls below $O(x^{-p-1})$. This leaves $\rho'(x)=\frac{V'(x)}{2\omega^2}(1+o(1))<0$, since $V'(x)<0$ for large $x$.
\item \emph{Exponential:} Since $e^{-\nu t}\le e^{-\nu x}$ for $t\ge x$ and $\frac{2}{\omega}\int_{x_1}^\infty|V|\,\dd t\le\frac{1}{2}$, bounding $e^{\nu x}|\rho'(x)|$ in Eq.~\eqref{eq:appell_volterra} gives $|\rho'|=O(e^{-\nu x})$ and hence $|2V\rho'|=O(e^{-2\nu x})$. Evaluating the leading $V'\rho$ integral directly then yields $\rho'(x)=-\frac{2\nu c}{\nu^2+4\omega^2}e^{-\nu x}(1+o(1))<0$.
\end{itemize}
Because both tail classes have $\int_{x_1}^{\infty}2\sqrt{\omega^2-V}\,\dd x=\infty$, an interval $[X,Y]\subset[x_1,\infty)$ satisfying Eq.~\eqref{eq:excess_phase} with $\rho'<0$ always exists, establishing Eq.~\eqref{eq:strict_gap} at every $\omega>0$.

\medskip\noindent\emph{Step 2: Tortoise-coordinate verification.}
For any metric potential $V(r)=cr^{-p}+O(r^{-p-1})$ and lapse $f(r)=1-2M/r+O(r^{-2})$ (with matching derivative remainders), we have $r/r_*=1+O(r_*^{-1}\ln r_*)$. Applying $\dd/\dd r_*=f\,\dd/\dd r$ repeatedly gives
\[
\frac{\dd^k V}{\dd r_*^k} = (-1)^k c\,p(p+1)\cdots(p+k-1)\,r_*^{-p-k}\!\left(1 + O\!\left(\frac{\ln r_*}{r_*}\right)\right)\,,
\]
which places Schwarzschild (all $l\ge s_{\mathrm f}$, $s_{\mathrm f}\in\{0,1,2\}$), Reissner--Nordstr\"om ($p=3$), Simpson--Visser ($M>0\Rightarrow p=3$), and Ellis--Bronnikov ($M=0\Rightarrow p=4$) in class~(T).

\subsection{\texorpdfstring{$s$}{s}-wave exactness, horizon-area slope, and higher spins}\label{app:swave}

\medskip\noindent\emph{Proof of Eq.~\eqref{eq:I_asymp}.}
Assume $V>0$ obeys $V(x)=O(|x|^{-2-\alpha})$ as $|x|\to\infty$ for some $\alpha>0$. To justify replacing $s(x)$ by $1/(2|x|)$ on $\{|x|\ge L\}$ uniformly as $\omega\to 0^+$, we bound the decay rate of $s(x)-\frac{1}{2|x|}$ directly from $\psi''=V\psi$.

For $x\ge 1$, the solution $\tilde\psi_0$ satisfies $\tilde\psi_0''=V\tilde\psi_0>0$ with $\tilde\psi_0(+\infty)=1$ and $\tilde\psi_0'(+\infty)=0$, so $\tilde\psi_0$ is convex and non-increasing, giving $1\le\tilde\psi_0(x)\le\tilde\psi_0(0)$. Integrating $\tilde\psi_0''=V\tilde\psi_0$ twice from $x$ to $+\infty$ yields
\begin{equation}\label{eq:psi_tilde_decay}
0 \le -\tilde\psi_0'(x) = \int_x^{\infty} V(t)\,\tilde\psi_0(t)\,\dd t = O(x^{-1-\alpha})\,,
\qquad
\tilde\psi_0(x) = 1 + O(x^{-\alpha})\,.
\end{equation}
Similarly, $\psi_0$ satisfies $\psi_0''=V\psi_0>0$ with $\psi_0'(-\infty)=0$ and $\psi_0'(+\infty)=a_0$, so $0\le\psi_0'(t)\le a_0$ everywhere and hence $\psi_0(t)\le\psi_0(0)+a_0 t=O(t)$ for $t\ge 1$. Integrating $\psi_0''=V\psi_0$ from $x$ to $+\infty$ gives
\begin{equation}\label{eq:psi_decay}
0 \le a_0 - \psi_0'(x) = \int_x^{\infty} V(t)\,\psi_0(t)\,\dd t = O(x^{-\alpha})\,.
\end{equation}
Integrating Eq.~\eqref{eq:psi_decay} from $1$ to $x$ then gives $\psi_0(x)=a_0 x\big(1+O(x^{-\beta})\big)$, where $\beta:=\min(\alpha,\tfrac{1}{2})>0$ handles all $\alpha>0$ simultaneously (including $\alpha=1$, where $\ln x = O(x^{1/2})$). Repeating the same steps for $x\le -1$ (swapping $\psi_0$ and $\tilde\psi_0$) and substituting into Eq.~\eqref{eq:s_d} yields
\begin{equation}\label{eq:s_decay_rate}
s(x) = \frac{1}{2|x|}\Big(1 + O\big(|x|^{-\beta}\big)\Big)\,,
\qquad
\left|s(x) - \frac{1}{2|x|}\right| = O\big(|x|^{-1-\beta}\big)\,.
\end{equation}

To bound how much replacing $s(x)$ by $1/(2|x|)$ changes the integrand of Eq.~\eqref{eq:I_s_exact}, denote that integrand by $q_\omega(z):=z^2/\sqrt{\omega^2+z^2}$ for $z\ge 0$. Differentiating directly shows that its slope stays bounded below $2$, uniformly in $\omega$:
\begin{equation}\label{eq:q_slope}
q_\omega'(z) = \frac{z}{\sqrt{\omega^2 + z^2}}\left(1 + \frac{\omega^2}{\omega^2 + z^2}\right) \in [0, 2)\,.
\end{equation}
By the mean-value theorem, $|q_\omega(a)-q_\omega(b)|\le 2|a-b|$. Applying this to $a=s(x)$ and $b=1/(2|x|)$ together with Eq.~\eqref{eq:s_decay_rate} bounds the tail-replacement error uniformly in $\omega>0$:
\begin{equation}\label{eq:tail_err}
\left|\int_{|x|\ge L}\!\left(q_\omega(s(x)) - q_\omega\!\left(\frac{1}{2|x|}\right)\right)\!\dd x\right|
\le 2\int_{|x|\ge L}\left|s(x) - \frac{1}{2|x|}\right|\dd x = O(L^{-\beta})\,.
\end{equation}
Combining this uniform error with the core limit~\eqref{eq:core_int} (whose remainder $\epsilon(L)$ vanishes as $L\to\infty$) and the tail integral~\eqref{eq:tail_int} cancels $\ln L$ and gives
\begin{equation}\label{eq:limsup_hw}
\limsup_{\omega\to 0^+}\left|I[h_\omega] - \ln\!\left(\frac{a_0}{\omega}\right)\right| \le |\epsilon(L)| + O(L^{-\beta})\,.
\end{equation}
Letting $L\to\infty$ sends the right-hand side to zero, proving Eqs.~\eqref{eq:I_hw_log} and~\eqref{eq:I_asymp}.

\medskip\noindent\emph{Proof of Eq.~\eqref{eq:sigma_above}.}
To extract the $O(M\omega)$ term of Eq.~\eqref{eq:bh_bound} for metric~\eqref{eq:static_bh} with $V_0>0$, we expand $1/f(r)=1+2M/r+O(r^{-2})$ at large $r$. Integrating term by term gives $J(r)=r^{-1}+Mr^{-2}+O(r^{-3})$ and therefore $s(r)=\frac{1}{2r}-\frac{M}{2r^2}+O(r^{-3})$. Because $s(r)/f(r)=-J'(r)/(2J(r))$, the static correction $s/f-1/(2r)$ is the exact derivative $-\frac{1}{2}(\ln(rJ(r)))'$, which integrates over $[R_0,\infty)$ directly to $\frac{1}{2}\ln(R_0 J(R_0))$. Splitting $I[h_\omega]$ at a fixed large radius $R_0>r_H$, we separate the leading outer tail $q_\omega(1/(2r))$ (which integrates to $\frac{1}{2}\arcsinh(1/(2\omega R_0))$) and this static correction from the remaining $O(M\omega)$ difference. Changing variable to $z=1/(2\omega r)$ converts that remainder on $[R_0,\infty)$ into
\begin{equation}\label{eq:slope_int}
\int_{R_0}^{\infty}\!\left[\frac{q_\omega(s)}{f} - q_\omega\!\left(\frac{1}{2r}\right)
- \left(\frac{s}{f} - \frac{1}{2r}\right)\right]\!\dd r
= M\omega\int_0^{1/(2\omega R_0)}\!\left(\frac{z^3}{(1+z^2)^{3/2}} - 1\right)\!\dd z
+ O\!\left(\omega^2\ln\frac{1}{\omega}\right)\,.
\end{equation}
Extending the upper limit to $\infty$ introduces only $O(\omega^2 R_0)$, so Eq.~\eqref{eq:antideriv} gives $-2M\omega$. Near the horizon ($r_*\to-\infty$), $f$ vanishes linearly at $r_H$ and $r-r_H$ decays exponentially in $r_*$, so the inner region $(r_H,R_0]$ contributes no $O(\omega)$ term and leaves
\begin{equation}\label{eq:horizon_outer_cancel}
I[h_\omega]
= \frac{1}{2}\ln\!\left(\frac{1}{r_H^2\omega\,J(R_0)}\right)
+ \frac{1}{2}\ln\!\left(\frac{1}{\omega R_0}\right)
+ \frac{1}{2}\ln\big(R_0 J(R_0)\big) - 2M\omega + O\!\left(\omega^2\ln\frac{1}{\omega}\right)\,.
\end{equation}
Both $R_0$ and $J(R_0)$ cancel, leaving $I[h_\omega]=\ln\frac{1}{r_H\omega}-2M\omega+O(\omega^2\ln(1/\omega))$. Substituting this into $\sigma_{h_\omega}=(\pi/\omega^2)\sech^2 I[h_\omega]$ then gives $\sigma_{h_\omega}/A_H=1+4M\omega+O(\omega^2\ln(1/\omega))$, proving Eq.~\eqref{eq:sigma_above}.

\medskip\noindent\emph{Proof of Eq.~\eqref{eq:l_ratio_exact}.}
For any multipole ($l\ge 0$) on Schwarzschild, the static solutions behave as $\psi_0(x)\sim c_+ x^{l+1}$ and $\tilde\psi_0(x)\sim c_- x^{-l}$ at large positive $x=r_*$, while near the horizon ($x\to -\infty$) $\psi_0(x)\to\psi_0(-\infty)$ and $\tilde\psi_0(x)\sim a_{\mathrm H}|x|$. Evaluating the constant Wronskian $a_0=\psi_0'\tilde\psi_0-\psi_0\tilde\psi_0'$ at both ends gives $a_0=(2l+1)c_+c_-=\psi_0(-\infty)a_{\mathrm H}$, so $s(x)=a_0/(2\psi_0\tilde\psi_0)$ approaches $(2l+1)/(2x)$ as $x\to +\infty$ and $1/(2|x|)$ as $x\to -\infty$.

Just as in Section~\ref{sec:swave_exact}, we split $I[h_\omega]$ in Eq.~\eqref{eq:I_s_exact} at a large matching radius $L$ ($1\ll L/M\ll 1/(M\omega)$) into the horizon tail, the core, and the outer tail:
\begin{equation}\label{eq:l_split}
I[h_\omega] = \int_{-\infty}^{-L} q_\omega(s)\,\dd x
+ \int_{-L}^{L} q_\omega(s)\,\dd x
+ \int_{L}^{\infty} q_\omega(s)\,\dd x\,.
\end{equation}
On the two tails, replacing $s(x)$ by $1/(2|x|)$ and $(2l+1)/(2x)$ introduces a uniform error $O(L^{-1}\ln L)$ (by $|q_\omega'|<2$, as in Eq.~\eqref{eq:tail_err}), and both tail integrals evaluate in closed form as $\omega L\to 0^+$:
\begin{equation}\label{eq:l_tails}
\begin{aligned}
\int_{-\infty}^{-L} q_\omega\!\left(\frac{1}{2|x|}\right)\dd x
&= \frac{1}{2}\arcsinh\!\left(\frac{1}{2\omega L}\right)
= \frac{1}{2}\ln\!\left(\frac{1}{\omega L}\right) + o(1)\,, \\[4pt]
\int_{L}^{\infty} q_\omega\!\left(\frac{2l+1}{2x}\right)\dd x
&= \frac{2l+1}{2}\arcsinh\!\left(\frac{2l+1}{2\omega L}\right)
= \frac{2l+1}{2}\ln\!\left(\frac{2l+1}{\omega L}\right) + o(1)\,.
\end{aligned}
\end{equation}
On the core $[-L,L]$, sending $\omega\to 0^+$ reduces $q_\omega(s)$ to $s=\frac{1}{2}(\psi_0'/\psi_0-\tilde\psi_0'/\tilde\psi_0)$, which integrates directly as in Eq.~\eqref{eq:core_int}:
\begin{equation}\label{eq:l_core}
\lim_{\omega\to 0^+}\int_{-L}^{L} q_\omega(s)\,\dd x
= \frac{1}{2}\ln\!\left(\frac{\psi_0(L)\,\tilde\psi_0(-L)}{\tilde\psi_0(L)\,\psi_0(-L)}\right)
= (l+1)\ln L + \frac{1}{2}\ln\!\left(\frac{c_+\,a_{\mathrm H}}{c_-\,\psi_0(-\infty)}\right) + o(1)
\end{equation}
as $L\to\infty$. Adding Eqs.~\eqref{eq:l_tails} and~\eqref{eq:l_core} cancels $(l+1)\ln L$ and gives, upon letting $L\to\infty$,
\begin{equation}\label{eq:l_master}
I[h_\omega] = (l+1)\ln\frac{1}{\omega} + \frac{2l+1}{2}\ln(2l+1)
+ \frac{1}{2}\ln\!\left(\frac{c_+\,a_{\mathrm H}}{c_-\,\psi_0(-\infty)}\right) + o(1)\,.
\end{equation}

We now read off the four constants for each family. For dominant spin modes ($l=s_{\mathrm f}\in\{1,2\}$), Eqs.~\eqref{eq:s_spin}--\eqref{eq:J_spin_closed} with $\psi_0(r)=r^{l+1}$ and $\tilde\psi_0(r)=r^{l+1}J_l(r)$ give $c_+=1$, $c_-=(2l+1)^{-1}$, $\psi_0(-\infty)=(2M)^{l+1}$, and $a_{\mathrm H}=(2M)^{-(l+1)}$ (since $-\ln(1-2M/r)\sim |x|/(2M)$ near the horizon). For scalar modes ($s_{\mathrm f}=0$, $l\ge 0$), $\psi_0(r)=r P_l(r/M-1)$ and $\tilde\psi_0(r)=r Q_l(r/M-1)$ give $\psi_0(-\infty)=2M$ and $a_{\mathrm H}=1/2$ at the horizon (from $P_l(1)=1$ and $Q_l(z)\sim\frac{1}{2}\ln\frac{z+1}{z-1}$ near $z=1$), while at large $r$ the leading Legendre asymptotics give
\[
c_+ = \frac{(2l)!}{2^l\,(l!)^2\,M^l}\,,
\qquad
c_- = \frac{2^l\,(l!)^2\,M^{l+1}}{(2l+1)!}\,.
\]
Substituting these constants into Eq.~\eqref{eq:l_master} leaves
\begin{equation}\label{eq:l_I_both}
\begin{aligned}
I[h_\omega] &= (l+1)\ln\frac{1}{M\omega}
+ \frac{1}{2}\ln\!\left(\frac{(2l)!\,(2l+1)!\,(2l+1)^{2l+1}}{4^{l+1}\,(l!)^4}\right) + o(1)
\qquad (s_{\mathrm f}=0,\;l\ge 0)\,,\\[4pt]
I[h_\omega] &= (l+1)\ln\frac{2l+1}{2M\omega} + o(1)
\qquad (l=s_{\mathrm f}\in\{1,2\})\,.
\end{aligned}
\end{equation}
Inserting Eq.~\eqref{eq:l_I_both} into $T_{h_\omega}(\omega)\sim 4e^{-2I[h_\omega]}$ and dividing by the exact Starobinsky--Unruh--Page low-frequency transmission~\cite{Starobinsky1973,Unruh1976,Page1976},
\begin{equation}\label{eq:page_low_w}
T_{l,s_{\mathrm f}}(\omega)
= 4\left[\frac{(l - s_{\mathrm f})!\,(l + s_{\mathrm f})!}{(2l)!\,(2l+1)!!}\right]^2 (2M\omega)^{2l+2}\big(1 + o(1)\big)\,,
\end{equation}
cancels $(2M\omega)^{2l+2}$ and all remaining factorials (using $(2l)!/(2l+1)!=1/(2l+1)$ for $s_{\mathrm f}=0$), proving Eq.~\eqref{eq:l_ratio_exact}.

\subsection{Scale-invariant centrifugal gap}\label{app:centrifugal}

Fix $l\ge 1$ and a continuous $V_l\in L^1(\mathbb R)$ with $V_l(x)=l(l+1)/x^2+O(x^{-3}\ln x)$ as $x\to+\infty$ and $T_l(\omega)\to 0$ (equivalently $\etainf(\omega)\to\infty$) as $\omega\to 0^+$. We switch to the wavelength coordinate $u=\omega x$ with rescaled profile $H_\omega(u)=h(u/\omega)/\omega$ and rescaled potential $W_\omega(u)=V_l(u/\omega)/\omega^2$, so that $\omega$ cancels from the action integrand $\theta_\omega$ and from $\Im w$. We want a lower bound on the defect $I[h]-\etainf(\omega)$ that stays strictly positive as $\omega\to 0$. We assume $I[h]-\etainf(\omega)\le 1$, since otherwise the gap is already at least $1$.

\medskip\noindent\emph{Step 1: Scale-invariant limit.}
We restrict to $u\ge U_0:=2\sqrt{l(l+1)}$, strictly past the turning point, so that $l(l+1)/u^2\le 1/4$ and the wave propagates freely. On $[U_0,\infty)$, the error $\delta W_\omega(u)=W_\omega(u)-l(l+1)/u^2$ integrates to $O(\omega\ln(1/\omega))$ and vanishes as $\omega\to 0$. By outgoing Volterra perturbation theory, the rescaled wave $\tilde\psi_\omega(u)=\psi(u/\omega)$ converges in $C^1([U_0,\infty))$ to the outgoing Riccati--Hankel function $\hat h_l^{(1)}(u)$, whose intensity $\rho_l$ in Eq.~\eqref{eq:hankel_rho} decreases strictly. For small $\omega$, $|\delta W_\omega|\le 1/4$, which keeps the local squared wavenumber strictly positive and bounded:
\begin{equation}\label{eq:W_bounds}
\frac{1}{2} \le 1 - W_\omega(u) \le \frac{5}{4}
\qquad \text{on } [U_0,\infty)\,.
\end{equation}

\medskip\noindent\emph{Step 2: Uniform buffer lemma.}
Because $\etainf(\omega)\to\infty$ as $\omega\to 0$, we bound $H_\omega$ locally rather than globally. Writing $\tilde\psi_\omega'/\tilde\psi_\omega=a_\omega+\ii b_\omega$ (with $b_\omega=1/|\tilde\psi_\omega|^2>0$) and computing $|w|$ from Eq.~\eqref{eq:w}, we relate the local rapidity $\eta$ directly to $H_\omega$:
\begin{equation}\label{eq:cosh_2eta}
\cosh\!\big(2\eta(u/\omega)\big) = \frac{H_\omega(u)^2 + a_\omega(u)^2 + b_\omega(u)^2}{2\,b_\omega(u)\,H_\omega(u)}\,.
\end{equation}
To keep $|\Im w|$ bounded away from zero later, we must prevent $H_\omega$ from escaping to $\infty$ or $0$ as $\omega\to 0$ (otherwise $|\Im w|$ would collapse and $w$ could absorb the free-spin rotation cheaply). Because $1-W_\omega$ lies inside $[1/2,5/4]$, we pick any convenient enclosing interval, namely $[1/4,4]$, and rule out $H_\omega$ staying above $4$ or below $1/4$ across a long buffer $[U_0,U_1]$ of length $L_1=U_1-U_0$.

To handle both extremes in one calculation, we set $z=1/H_\omega$ when $H_\omega>4$ ($c=3/4$) and $z=H_\omega$ when $H_\omega<1/4$ ($c=1/4$), so $0<z<1/4$ in both cases. Substituting $H_\omega=1/z$ or $H_\omega=z$ into Eq.~\eqref{eq:cosh_2eta} gives
\[
\cosh\!\big(2\eta(u/\omega)\big) =
\begin{cases}
\dfrac{1 + (a_\omega^2 + b_\omega^2)\,z^2}{2\,b_\omega\,z}\,, & H_\omega > 4\,,\\[10pt]
\dfrac{z^2 + a_\omega^2 + b_\omega^2}{2\,b_\omega\,z}\,, & H_\omega < 1/4\,.
\end{cases}
\]
Because $a_\omega$ and $b_\omega$ converge uniformly on $[U_0,\infty)$ to bounded functions with $b_\omega$ strictly bounded away from zero, and $0<z<1/4$, the factors multiplying $1/z$ in both cases stay between positive constants $m_\pm \le M_\pm$ that depend only on $U_0$ and not on $\omega$:
\[
\frac{m_\pm}{z(u)} \le \cosh\!\big(2\eta(u/\omega)\big) \le \frac{M_\pm}{z(u)}
\qquad \text{on } [U_0,U_1]\,.
\]
Using the elementary inequality $\frac{1}{2}e^{2\eta} \le \cosh(2\eta) \le e^{2\eta}$ (valid for all $\eta\ge 0$) and taking logarithms, we isolate $\eta$:
\[
\frac{1}{2}\ln\frac{m_\pm}{z(u)} \le \eta(u/\omega) \le \frac{1}{2}\ln\frac{2M_\pm}{z(u)}\,.
\]
Subtracting the lower bound at $u=U_1$ from the upper bound at $u=U_0$ yields
\begin{equation}\label{eq:eta_diff_z}
\eta(U_0/\omega) - \eta(U_1/\omega) \le \frac{1}{2}\ln\frac{z(U_1)}{z(U_0)} + K_\pm\,,
\qquad
K_\pm := \frac{1}{2}\ln\frac{2M_\pm}{m_\pm}\,,
\end{equation}
where $K_\pm$ depends only on $U_0$ and not on $\omega$. Integrating the non-negative defect density $\theta+\eta'$ across $[U_0/\omega,U_1/\omega]$ and using $I[h]-\etainf\le 1$ gives $\int_{U_0}^{U_1}\theta_\omega\,\dd u + \eta(U_1/\omega) - \eta(U_0/\omega) \le 1$. Substituting Eq.~\eqref{eq:eta_diff_z} and writing $\frac{1}{2}\ln\big(z(U_1)/z(U_0)\big) = \int_{U_0}^{U_1}\frac{z'}{2z}\,\dd u$ gives the upper bound
\begin{equation}\label{eq:buf_upper}
\int_{U_0}^{U_1}\!\left(\theta_\omega - \frac{z'}{2z}\right)\dd u \le 1 + K_\pm\,.
\end{equation}

On the other hand, staying outside $[1/4,4]$ forces a large mismatch $|g_\omega|\ge c/z$ by Eq.~\eqref{eq:W_bounds}, which gives the lower bound
\begin{equation}\label{eq:z_lower}
\theta_\omega - \frac{z'}{2z}
\ge \frac{\sqrt{(z')^2 + c^2} - z'}{2z}
\ge 2\left(\sqrt{(z')^2 + c^2} - z'\right)
\ge 2c - 2z'\,.
\end{equation}
Integrating Eq.~\eqref{eq:z_lower} over $[U_0,U_1]$ and using $z(U_1)-z(U_0)<1/4$, we obtain a lower bound that grows linearly with the buffer length $L_1$:
\begin{equation}\label{eq:buf_lower}
\int_{U_0}^{U_1}\!\left(\theta_\omega - \frac{z'}{2z}\right)\dd u \ge 2c\,L_1 - \frac{1}{2}\,,
\end{equation}
which equals $\frac{3}{2}L_1-\frac{1}{2}$ for $H_\omega>4$ and $\frac{1}{2}L_1-\frac{1}{2}$ for $H_\omega<1/4$. Choosing $L_1$ large enough (specifically $L_1>2(\max(K_+,K_-)+2)$) makes Eq.~\eqref{eq:buf_lower} contradict Eq.~\eqref{eq:buf_upper} in both regimes. By continuity, $H_\omega$ must enter $[1/4,4]$ at some point $u_L\in[U_0,U_1]$, where Eq.~\eqref{eq:cosh_2eta} keeps $\eta(u_L/\omega)$ below an $\omega$-independent constant $K_0$.

\medskip\noindent\emph{Step 3: Scale-invariant gap.}
Now we pick an adjacent window $[U_1,U_2]$ wide enough that the free-spin phase across it exceeds $\pi$. Because the total defect is at most $1$, $\eta$ can grow by at most $1$ between $u_L/\omega$ and any point in $[U_1/\omega,U_2/\omega]$, keeping $\eta\le K_0+1$ across the window. By Eq.~\eqref{eq:cosh_2eta}, this traps $H_\omega$ between finite positive bounds on $[U_1,U_2]$, and our defect budget bounds the local action on the window by $K_0+2$. Because $\omega$ has cancelled from $\Im w$ in Eq.~\eqref{eq:Imw}, repeating the half-disk Cauchy--Schwarz proof of Section~\ref{sec:strict_gap} on $[U_1,U_2]$ gives a frequency-independent constant $\delta_l^*(V_l)>0$ such that $\liminf_{\omega\to 0^+}(I_*(V_l,\omega)-\etainf(\omega))\ge\delta_l^*(V_l)$. Using $\etainf(\omega)\to\infty$ then gives $T_*(\omega)/T_l(\omega)=\sech^2 I_*/\sech^2\etainf=e^{-2(I_*-\etainf)}(1+o(1))$, proving Eq.~\eqref{eq:centrifugal_gap}.

\section{Numerical methods and verification}\label{app:numerics}

All tables, Hawking integrals, global optimisations, and figures are produced by standalone Python~3 scripts.

\medskip\noindent\emph{Exact scattering.}
For black holes, we integrate the radial wave equation outward from the near-horizon region with purely ingoing horizon boundary data, using an adaptive fourth-order Runge--Kutta scheme in a logarithmic radial coordinate, and stop far in the asymptotic free-wave zone. For traversable wormholes, we integrate backward across the throat from large positive radius to large negative radius. Flux conservation ($|A|^2-|B|^2=1$) holds to $4\times 10^{-8}$ across all $l=0$ black-hole runs ($5\times 10^{-7}$ for wormholes), and relative flux conservation ($\big||A|^2-|B|^2-1\big|/|A|^2$) holds to $2\times 10^{-10}$ across all higher multipoles (and $2\times 10^{-14}$ in the lowest-frequency rows). Pushing the outer matching radius four times farther out or halving the step size changes all reported transmission probabilities by at most $1.5\times 10^{-6}$ relative.

\medskip\noindent\emph{Bound and Hawking integrals.}
We evaluate $I[h_\omega]$ and $I[h_{\mathrm{match}}]$ with composite Simpson's rule across the core and add the analytic asymptotic tails, keeping integration errors below $10^{-7}$. We compute the Hawking integrals in Table~\ref{tab:hawking} with Simpson's rule over $M\omega\in[0,0.60]$ (omitted high-frequency tail below $1.8\times 10^{-9}$). Halving the frequency spacing shifts all entries by at most $6\times 10^{-5}$ relative.

\medskip\noindent\emph{Global variational optimisation.}
On a graded grid refined near the barrier, we discretise $u=\ln h$ (evaluating $V$ at each cell midpoint) and minimise the strictly convex regularised action
\begin{equation}\label{eq:I_disc}
I_\varepsilon[u] = \frac{1}{2}\sum_i\sqrt{\left(\frac{u_{i+1}-u_i}{\Delta x_i}\right)^2 + g\big(x_{i+1/2},e^{u_{i+1/2}}\big)^2 + \varepsilon^2}\,\Delta x_i
\end{equation}
using exact tridiagonal damped Newton continuation as $\varepsilon\to 0$. For Schwarzschild $l=0$, we then evaluate the unregularised continuous integral of the resulting piecewise-linear profile plus the outer WKB tail, yielding an upper bound on $I_*$. Strict convexity guarantees that the Newton stationary point is the unique global minimum on the grid. As a direct check, starting from flat, high, and low initial profiles converges to the same minimum.

Refining the Schwarzschild grid from $N=800$ to $1600$ shifts $I_*$ by at most $1.7\times 10^{-5}$ across all rows of Table~\ref{tab:schw_riccati}. On the scale-invariant tail $V_l(u)=l(l+1)/u^2$, we optimise on a logarithmically spaced domain $[u_{\min},u_{\max}]$ with static-mode inner boundary $H(u_{\min})=\sqrt{1+l(l+1)/u_{\min}^2}$, WKB outer boundary $H(u_{\max})=\sqrt{1-l(l+1)/u_{\max}^2}$, and analytic outer WKB tail $l(l+1)/(4u_{\max}^2)$. Expanding the domain and mesh from $([0.005,80],N=600)$ through $([0.002,150],N=1200)$ to $([0.001,200],N=2400)$ converges smoothly:
\begin{align*}
l=1:&\quad 0.8837 \longrightarrow 0.8844 \longrightarrow 0.8847\,,\\
l=2:&\quad 0.8084 \longrightarrow 0.8096 \longrightarrow 0.8102\,,\\
l=3:&\quad 0.7542 \longrightarrow 0.7560 \longrightarrow 0.7567\,,
\end{align*}
whose final increments set the uncertainties in Eq.~\eqref{eq:centrifugal_ceilings}.

\end{document}